\documentclass[10pt,twocolumn,letterpaper]{article}

\usepackage[pagenumbers]{cvpr} % To force page numbers, e.g. for an arXiv version

\usepackage{minitoc}
\usepackage[toc,page,header]{appendix}

\usepackage[T1]{fontenc}
\usepackage{multirow}
\usepackage{longtable}

\usepackage{cuted}
\usepackage{capt-of}

\usepackage{xcolor}
\usepackage{pifont}

\newcommand{\cmark}{\textcolor{green!60!black}{\ding{51}}}
\newcommand{\xmark}{\textcolor{red}{\ding{55}}}

\definecolor{cvprblue}{rgb}{0.21,0.49,0.74}
\usepackage[pagebackref,breaklinks,colorlinks,allcolors=cvprblue]{hyperref}

\def\confName{CVPR}
\def\confYear{2027}

\title{Anatomy-Guided Tokenization for 3D Medical Vision–Language Learning}

\author{
Fabian Ozga$^{1}$ \quad 
Wenxuan Li$^{2,3,4}$ \quad
Pedro R. A. S. Bassi$^{2,3,4}$ \quad
Zongwei Zhou$^{2}$ \\
Arkadiusz Sitek$^{3,4}$ \quad
Łukasz Struski$^{1}$ \quad
Jacek Tabor$^{1}$ \quad
Szymon P{\l}otka$^{1}$ \\[5pt]
$^{1}$Jagiellonian University \quad
$^{2}$Johns Hopkins University \\
$^{3}$Massachusetts General Hospital \quad
$^{4}$Harvard Medical School
}
\begin{document}
\maketitle

\begin{strip}
  \centering
  \includegraphics[width=\textwidth]{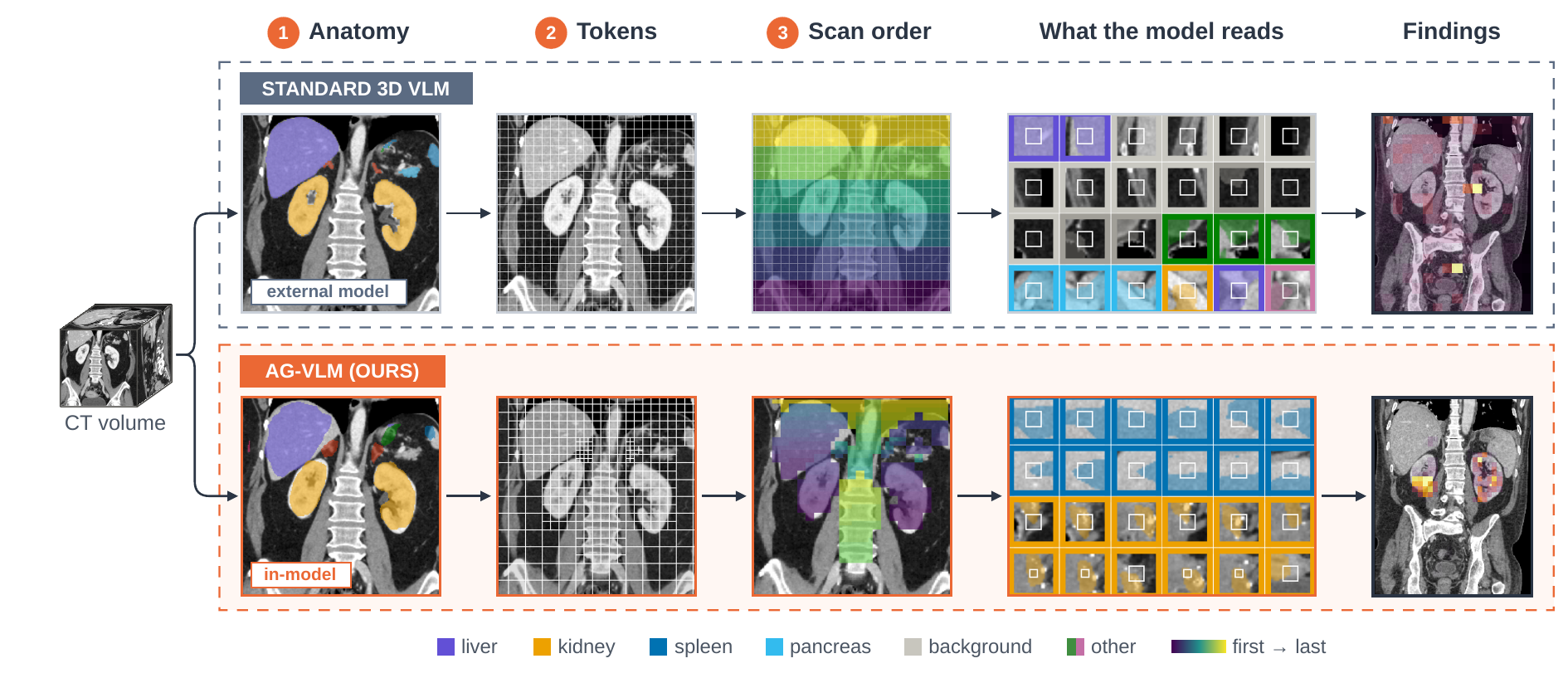}
  \captionof{figure}{\textbf{Comparison between standard 3D VLM vs.\ our proposed AG-VLM.}
  Each column is one stage.
  \emph{Anatomy:} anatomy-aware models obtain organ masks from a separate segmentation network; AG-VLM predicts them inside the same network.
  \emph{Tokens:} uniform 12\,mm patches everywhere vs.\ 6--48\,mm blocks guided by the predicted anatomy.
  \emph{Scan order:} every token is colored by its position in the sequence; raster order sweeps through the volume regardless of anatomy, whereas AG-VLM scans organ by organ.
  \emph{What the sequence model reads?} 24 consecutive tokens of each sequence, read row by row, each shown as a 36\,mm coronal CT crop through the token (white square: token extent; frame and tint: the token's organ; grey frame: background).
  In raster order, organs and background alternate; in AG-VLM's order, one organ follows the other (here the spleen, then the kidney).
  Adaptive tokens and the dropped background run shorten the sequence from 26.9k to 6.0k tokens for this Merlin test study.}
  \label{fig:teaser}
\end{strip}

\begin{abstract}
Uniform patching and raster serialization in 3D medical
vision--language models allocate tokens independently of
anatomy and can interleave organ-specific evidence with
background. We introduce the \textbf{A}natomy-\textbf{G}uided
\textbf{V}ision--\textbf{L}anguage \textbf{M}odel (AG-VLM),
which uses internally predicted anatomy to guide token
allocation, sequence construction, and feature aggregation.
Adaptive patching allocates finer spatial resolution to
anatomical structures and reduces token allocation to
background regions. Anatomical token sorting groups tokens
by organ identity while retaining spatial ordering within
each organ, forming contiguous anatomical subsequences
for a bidirectional state-space backbone. An anatomy-guided
readout then aggregates contextualized organ representations
for alignment with corresponding radiology report text.
These components integrate anatomical localization and
volumetric encoding within a single network, without
requiring externally supplied segmentation masks at inference.
We train AG-VLM on two publicly available datasets, Merlin
and CancerVerse, and evaluate zero-shot and supervised disease classification,
alongside downstream anatomical segmentation probing.
Qualitative comparisons further show that AG-VLM grounds
zero-shot classification in the relevant anatomy, concentrating
finding-specific score contributions within the target organs,
while competing VLMs exhibit more diffuse and off-organ
activations. Code for AG-VLM is publicly available at \url{https://github.com/gmum/AGVLM}.
\end{abstract}

\begin{figure*}[!t]
  \centering
  \includegraphics[width=\textwidth]{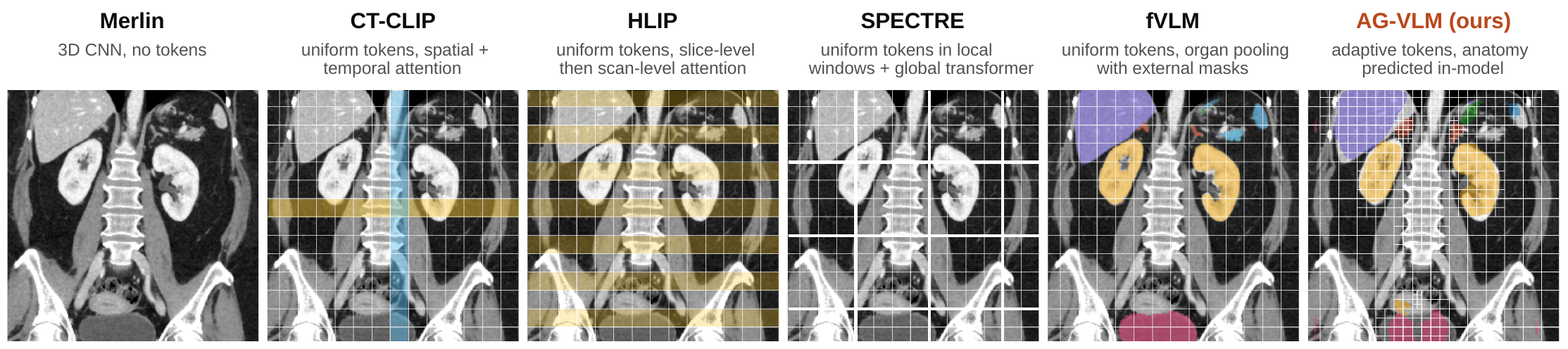}
  \caption{\textbf{How the compared models process the same CT} under the shared benchmark settings (field of view $320{\times}256{\times}320$ voxels at 1.5\,mm).
  Merlin is a 3D CNN without tokens on a $224{\times}224{\times}320$ crop.
  CT-CLIP, HLIP, SPECTRE and fVLM use uniform $16^3$ tokens (24\,mm) and differ in how they attend.
  CT-CLIP uses factorized spatial (highlighted row) and temporal (column) attention.
  HLIP attends within slices, then across the scan (bands).
  SPECTRE uses 96\,mm windows plus a global combiner (thick lines).
  fVLM pools organs with external TotalSegmentator masks.
  AG-VLM uses 6--48\,mm tokens placed by its own predicted anatomy.}
  \label{fig:methods}
\end{figure*}

\section{Introduction}

Many patch-based 3D medical vision-language models (VLMs)
represent CT volumes using uniform, fixed-size blocks
\cite{hamamci2026generalist,zhao2026towards,
claessens2026scaling,shui2025large}.
However, anatomical structures vary substantially in size,
shape, and spatial extent, creating a mismatch between
geometric tokenization and anatomical organization.
Fine patches preserve spatial detail but produce long
sequences throughout the volume, whereas coarse patches
may mix small structures with surrounding tissue.
Token ordering introduces a related limitation:
raster serialization follows spatial coordinates, so tokens
belonging to the same organ can be interleaved with tokens
from other structures. For sequential backbones, integrating
organ-specific information may therefore require propagating
it through intervening tokens from unrelated tissues.

Recent medical VLMs incorporate anatomy through regional
image--text alignment, organ-specific pooling, or
anatomy-conditioned feature processing
\cite{shui2025large,gao2026learning,shi2026diseasecentric,
cao2025boosting,plotka2026anatomyactivated,mert2026multimodal}.
Although these approaches improve anatomical guidance,
using anatomy to supervise or aggregate features does not
necessarily adapt the spatial resolution or ordering of
the encoder's input tokens. Approaches that additionally
require external organ masks at inference introduce a
separate segmentation stage before VLM processing.
As illustrated in Figure~\ref{fig:methods},
these distinctions motivate using anatomy to guide both
token allocation and sequence organization, reflecting
the anatomy-centered interpretation of scans in clinical
practice \cite{liu2026mimicking}.

To address these limitations, we introduce the \textbf{A}natomy-\textbf{G}uided \textbf{V}ision-\textbf{L}anguage \textbf{M}odel
(AG-VLM), which predicts organ masks internally and uses
them to guide tokenization and sequence construction.
Our \emph{Adaptive Patching} strategy allocates smaller blocks
to anatomical structures and larger blocks to background,
reducing the number of tokens devoted to less informative
regions. Our \emph{Anatomical Token Sorting} strategy then
groups tokens by organ identity, presenting each organ as
a contiguous subsequence to the sequence model.
Together, these components integrate anatomical localization,
adaptive tokenization, and sequence organization within
a single model, without requiring an external segmentation
network at inference.
We evaluate the resulting representations on abnormality and disease
classification, alongside anatomical segmentation probing. In summary, our main contributions are as follows:

\begin{enumerate}
    \item \textbf{Anatomy-guided tokenization and ordering.}
    We introduce \emph{Adaptive Patching} and
    \emph{Anatomical Token Sorting} to adapt token resolution
    to predicted anatomy and group tokens by organ identity.
    Together, these operations reduce token allocation to
    background regions and present each organ as a contiguous
    subsequence.

    \item \textbf{Integrated anatomy prediction.}
    AG-VLM predicts coarse organ maps internally and uses
    them to guide tokenization and ordering within the same
    forward pass. This integrates anatomical localization
    and volume encoding in a single network, without requiring
    an external segmenter or precomputed organ masks at inference.

    \item \textbf{Efficient 3D vision-language modeling.}
    We combine anatomy-guided tokenization and ordering with
    a Mamba-based backbone for efficient CT
    encoding. We evaluate the resulting representations across
    disease classification, abnormality classification,
    and anatomical probing.
\end{enumerate}

We train and evaluate AG-VLM on two publicly available computed tomography (CT) datasets, including Merlin \cite{blankemeier2026merlin} and CancerVerse \cite{li2026cancerverse}, comprising 49,662 scans across 32,194 patients. Experimental results demonstrate that AG-VLM consistently surpasses baseline medical VLMs across zero-shot abnormality and disease classification, as well as anatomical probing tasks in multimodal representation learning. Notably, AG-VLM exhibits a strong capability for accurate clinical finding identification in zero-shot classification settings.

\section{Related Work}

\paragraph{Medical Vision-Language Models (MedVLMs).} MedVLMs learn transferable representations
from medical images and associated text. Contrastive approaches
align visual and textual representations
\cite{zhang2022contrastive,huang2021gloria,wang2022medclip,
zhang2023biomedclip}, while instruction-tuned models connect
visual encoders to language models for question answering
and interactive interpretation
\cite{li2023llava,moor2023med,sellergren2025medgemma}.
Extending these approaches to volumetric CT requires capturing
3D context while associating localized abnormalities with
report content. Strategies include selecting representative
slices \cite{wang2024enhancing} and transferring knowledge
from 2D radiographs to volumetric encoders
\cite{cao2024bootstrapping}. Native volumetric models learn directly from CT--report pairs.
CT-CLIP \cite{hamamci2026generalist} learns scan-level
image--text alignment for zero-shot classification and retrieval,
while Merlin \cite{blankemeier2026merlin} additionally
incorporates structured electronic health record supervision.
Generative frameworks, including RadFM \cite{wu2025towards},
M3D \cite{bai2024m3d}, and CT-CHAT
\cite{hamamci2026generalist}, connect volumetric representations
to language models for question answering and report generation.
CTInstruct \cite{lei2026versatile} combines multi-granular
visual pretraining with instruction tuning for diagnosis,
segmentation, and generation. These developments establish
the importance of representations that support both
whole-scan interpretation and localized anatomical reasoning.

\paragraph{Anatomy-Guided Modeling.} Anatomy-guided vision-language learning introduces regional
structure by associating anatomical representations with
corresponding report descriptions. CT-GLIP
\cite{lin2024ct}, fVLM \cite{shui2025large}, and RADAR
\cite{zhang2026expert} investigate anatomical correspondence
beyond global scan--report alignment. Mask-dependent approaches
use predictions from pretrained segmenters, such as
TotalSegmentator \cite{wasserthal2023totalsegmentator},
to define regional inputs or extract anatomy-specific features.
TotalFM \cite{yamamoto2026totalfm} encodes organ-separated
volumes, while anatomy-contextualized adaptation
\cite{kenia2026anatomy} constructs organ embeddings from frozen
CT encoders and models their relationships. Other approaches introduce anatomical grounding through
different supervision and aggregation mechanisms.
MedVista3D \cite{li2025medvista3d} studies multi-scale global
and local alignment, while anatomical normality modeling
\cite{cao2025boosting} emphasizes regional abnormalities.
CT-DiagVLM \cite{shi2026diseasecentric} combines online
organ-mask prediction with disease-level contrastive learning.
Jolia \cite{khlaut2026jolia} instead learns concept-specific
cross-attention pooling without segmentation supervision,
and ASAP \cite{wang2026asap} combines anatomical supervision
with semantically adaptive visual--textual alignment. Anatomical structure also supports complementary learning
objectives. Mask-guided self-supervision uses spatial regions
to learn volumetric representations \cite{gao2026learning};
AnatoMask \cite{li2024anatomask} adapts pretraining masks
using reconstruction difficulty; and AIC-Net
\cite{jeon2025teaching} incorporates deformable anatomical
priors into segmentation. Language grounding further enables
text-prompted volumetric segmentation
\cite{zhao2025large,rokuss2026voxtell}, while segmentation
and report supervision can support report generation and
tumor segmentation, respectively
\cite{bassi2025radgpt,bassi2025scaling}. AG-VLM uses anatomical predictions to determine token resolution
and organ-wise ordering before the main sequence backbone.
Its anatomy predictor uses segmentation supervision during
training, but generates the maps internally at inference,
removing the need for an external segmentation network.

\paragraph{Efficient Volumetric Encoding.} Processing high-resolution CT volumes requires efficient
modeling of long spatial sequences. HLIP
\cite{zhao2026towards} organizes attention hierarchically
across slices, scans, and studies. SPECTRE
\cite{claessens2026scaling} combines local and global
transformers \cite{dosovitskiy2020image} with self-distillation and vision-language
alignment, making volumetric feature extraction more tractable.
State-space models such as Mamba \cite{gu2023mamba}
provide an alternative mechanism for long-sequence modeling.
Related segmentation architectures explore mixture-of-experts
designs with transformer \cite{plotka2024swin} and Mamba
\cite{xing2024segmambalongrangesequentialmodeling,xing2025segmamba,plotka2026mamba} backbones. These developments motivate considering both the cost of
processing tokens and how the token sequence is constructed. Figure~\ref{fig:methods} compares the evaluated CT encoders
under our benchmark configuration, highlighting differences
in spatial partitioning, context aggregation, and reliance
on external organ masks.
AG-VLM combines a bidirectional state-space backbone with
anatomy-guided spatial partitioning and serialization.
Adaptive patching reduces token allocation to background
regions, while organ-wise ordering places tokens with the
same anatomical identity in contiguous subsequences.
This couples efficient sequence modeling with explicit
control over where tokens are allocated and how anatomical
information enters the backbone.

\begin{figure*}[!t]
  \centering
  \includegraphics[width=\textwidth]{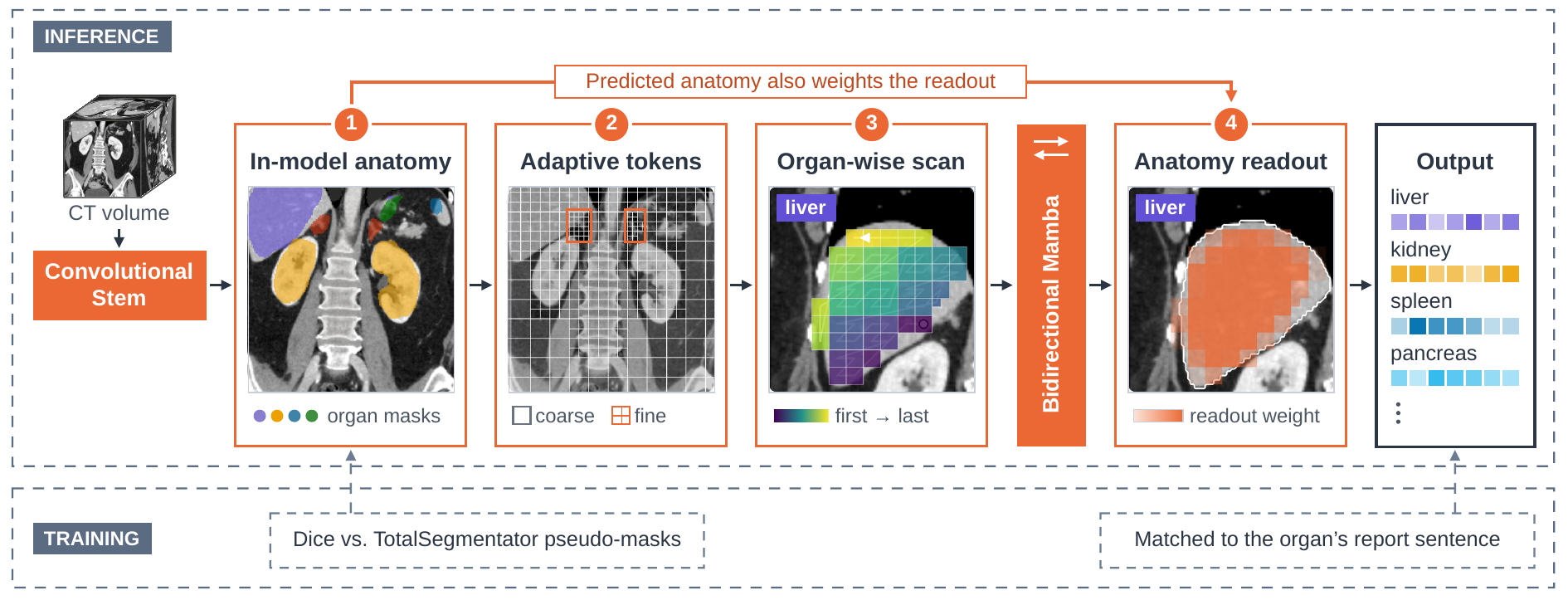}
  \caption{\textbf{Overview of AG-VLM.}
AG-VLM uses internally predicted anatomy to guide CT
tokenization, sequence organization, and readout, without
requiring an external segmenter or precomputed organ masks
at inference. Following a convolutional stem, the four
anatomy-guided components (orange) comprise:
(i)~internal anatomy prediction, supervised with a Dice loss
using TotalSegmentator masks;
(ii)~\emph{Adaptive Patching}, which assigns finer blocks
to predicted anatomical structures and coarser blocks
to background;
(iii)~\emph{Anatomical Token Sorting}, which groups tokens
into contiguous organ-specific subsequences and removes
background tokens; and
(iv)~anatomy-guided readout, which pools the bidirectional
Mamba features using one query per organ, with pooling
weights guided by predicted organ membership.
Panels (iii) and (iv) illustrate the liver:
(iii)~shows token order within its subsequence
(dark: first; yellow: last; white line: scan path),
while (iv)~shows the liver-query pooling weights
(orange) and the TotalSegmentator reference outline (white).
The resulting 19 organ-specific embeddings are aligned
with corresponding organ-level report sentences during
pretraining and used for downstream tasks.
Additional architectural and component details are provided
in Appendix Figures~\ref{fig:arch-changes}
and~\ref{fig:mech-anatomy}--\ref{fig:mech-alignment}.}
  \label{fig:overview}
\end{figure*}

\section{Methodology}
\label{sec:methodology}

AG-VLM encodes a CT volume $X\in\mathbb{R}^{1\times D\times H\times W}$ into $K=19$ organ embeddings aligned with organ-specific report descriptions.
The pipeline predicts anatomy, allocates variable-size tokens, orders them by organ identity, and aggregates their contextualized features (Figure~\ref{fig:overview}).
Anatomical localization and visual encoding share one convolutional stem, allowing inference without an external segmenter or supplied masks.
We describe the core operations below; formal partition properties and implementation details are provided in Appendices~\ref{appendix:partition}--\ref{appendix:arch}.

\subsection{In-Model Anatomy Prediction}
\label{sec:in-model-masks}

A stride-8 convolutional stem produces a shared feature field $\mathbf{F}=\Phi_{\mathrm{stem}}(X)$.
A decoder-free, pointwise anatomy head predicts $K$ organ logits from $\mathbf{F}$, while the same features are reused to embed visual tokens.
Trilinear upsampling and a sigmoid yield organ probabilities, which are pooled onto a $4^3$-voxel lattice:
\begin{equation}
\begin{aligned}
  \mathbf{P} &= \sigma\!\left(\operatorname{Upsample}(f_{\mathrm{mask}}(\mathbf{F}))\right),\\
  \mathbf{P}_4 &= \operatorname{stopgrad}\!\left(\operatorname{AvgPool}_{4^3}(\mathbf{P})\right).
\end{aligned}
\label{eq:anatomy-prior}
\end{equation}
Dice supervision against TotalSegmentator pseudo-masks~\cite{wasserthal2023totalsegmentator} trains the anatomy head.
The coarse lattice matches the finest token size: it supplies block-level anatomical guidance without an upsampling decoder.
At inference, probabilities above $0.5$ determine anatomical presence for partitioning and sorting; soft probabilities are retained for readout.
During training tokenization follows a teacher-to-prediction schedule, where reference masks guide token sizes and sorting early in training, while the model’s own predicted anatomy takes over in later epochs and at inference.
To preserve the anatomy head's dedicated Dice supervision, gradients are detached from $\mathbf{P}_4$, preventing the alignment objective from influencing anatomical predictions through routing or readout weights. 
Importantly, the shared stem remains fully end-to-end trainable, receiving gradients from downstream objectives through its reuse as input to the Mamba trunk, as well as from anatomy supervision.
Architecture and gradient paths are detailed in Appendix~\ref{appendix:arch}.

\subsection{Adaptive Patching}
\label{sec:adaptive-patching}

Uniform patching spends equal spatial resolution on small structures and homogeneous regions.
We instead partition the volume into non-overlapping cubic blocks with edge lengths $\{32,16,8,4\}$ voxels.
For each finest-grid cell $c$, an anatomical prior specifies a target edge length $q(c)$: $4$ for designated small structures, $8$ for other labeled anatomy, $16$ for tissue without a labeled organ, and $32$ for air.
Tissue is identified using an intensity threshold of $-900$ HU; the small-structure set and exact rules are given in Appendix~\ref{appendix:partition}.

Starting from $32^3$-voxel blocks, we recursively split a block $B$ into eight equal children whenever:
\begin{equation}
  e(B)>e^*(B), \qquad e^*(B)=\min_{c\subseteq B}q(c),
  \label{eq:split-rule}
\end{equation}
where $e(B)$ is its current edge length.
Otherwise, the block is retained as one token.
This rule refines any block containing a cell that requires finer resolution, while retaining larger tokens elsewhere.
The resulting leaves $\{\Omega_i\}_{i=1}^{L}$ tile the padded volume without overlap.
Bottom-up pooling of anatomical statistics and top-down splitting require $\mathcal{O}(N)$ time and memory for $N$ finest-grid cells.
Appendix~\ref{appendix:partition} gives the construction, proof, and complexity bound.

\subsection{Anatomical Token Sorting}
\label{sec:anatomical-sorting}

\begin{figure}[htbp]
  \centering
  \includegraphics[width=\columnwidth]{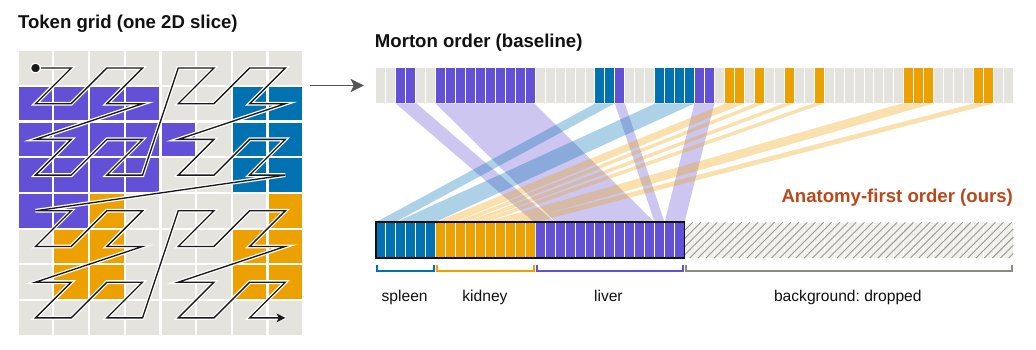}
  \caption{\textbf{Anatomical token sorting} on a toy $8{\times}8$ token grid.
  Morton (Z-curve) order interleaves the organs with background.
  Sorting by organ turns every organ, including both kidneys, into one contiguous run and keeps Morton order inside it.
  The background forms the terminal run, which is dropped.
  In AG-VLM, the same key orders the 3D adaptive blocks.}
  \label{fig:anatomical_sorting}
\end{figure}

State-space models are sensitive to sequence order~\cite{gu2023mamba}.
Raster and Morton scans can interleave an organ's tokens with unrelated anatomy and background.
We therefore group tokens by organ identity and preserve Morton locality within each group~\cite{guo2025mambairv2}.
Let $f(c)\in\{0,\ldots,K\}$ be the anatomical label of cell $c$, with $0$ denoting background.
Token $i$ receives the lowest nonzero label present in $\Omega_i$, or $a_i=0$ if none is present.
This assignment is used only for ordering; readout retains multi-organ probabilities for boundary blocks.

We sort tokens lexicographically by $(\nu_i,\mu(s_i))$, where $s_i$ is the block's lower corner, $\mu$ is its 3D Morton code~\cite{morton1966computer}, and $\nu_i=a_i-1$ for organs and $\nu_i=K$ for background (see Figure \ref{fig:anatomical_sorting}).
Each organ consequently occupies one contiguous run, and background forms a terminal suffix.
We discard this suffix before the trunk, leaving $n\leq L$ tokens.
Here, background includes all blocks with no labeled organ, regardless of block size.
The sort costs $\mathcal{O}(L\log L)$; its implementation and an illustrative comparison appear in Appendix~\ref{appendix:sorting}.

\subsection{Anatomy-Guided Vision--Language Learning}
\label{sec:ag-vlm}

\noindent
\textbf{Token encoding and sequence modeling.}
Each block is embedded from stem features $\mathbf{f}_i$ sampled trilinearly at its normalized center $\tilde{\mathbf{c}}_i$, its mean intensity $\boldsymbol{\mu}_i$, and learned tier and spatial embeddings:
\begin{equation}
  \mathbf{z}_i=\mathbf{W}_v[\mathbf{f}_i\parallel\boldsymbol{\mu}_i]
  +\mathbf{b}_v+\mathbf{e}_{\lambda_i}+\Phi(\tilde{\mathbf{c}}_i).
  \label{eq:token-embedding}
\end{equation}
Here, $\Phi$ is a learned, continuously sampled 3D positional field, so physical position is preserved after anatomical reordering.
The ordered sequence is processed by a bidirectional Mamba-2 trunk with independent forward and backward mixers, whose updates are averaged within each residual block.
The output tokens $\{\mathbf{t}_i\}_{i=1}^{n}$ retain intra-organ context in both directions.
Sampling, positional encoding, and the residual update are specified in Appendix~\ref{appendix:arch}.

\noindent
\textbf{Organ readout.} For each organ $k$, we pool the detached anatomy probabilities over each block to obtain a spatial prior $m_{k,i}$.
A pointwise affinity head predicts $a_{k,i}=\sigma(\operatorname{MLP}(\mathbf{t}_i)_k)$ from contextual features.
Their product $W_{k,i}=m_{k,i}a_{k,i}$ weights tokens for readout, combining anatomical support with learned appearance affinity.
A learned query $\mathbf{q}_k$ aggregates the tokens through weighted cross-attention:
\begin{equation}
  \mathbf{e}_k=\operatorname{L2}\!\left(
    \mathbf{g}_k\operatorname{CrossAttn}
    (\mathbf{q}_k,\{\mathbf{t}_i\};\{W_{k,i}\})\right),
  \label{eq:organ-readout}
\end{equation}
where $\mathbf{g}_k$ is an organ-specific projection.
The affinity head receives binary cross-entropy supervision from reference token labels during training.

\begin{table*}[t]
\centering
\small
\caption{\textbf{Classification performance and computational
efficiency on the official Merlin test set.}
We compare baselines and AG-VLM using
AUROC (\%) for zero-shot and supervised abnormality and
disease classification. Efficiency metrics include parameter
count (M), computation (GFLOPs), GPU memory usage (GB), and
throughput (voxels/s). Parameter counts exclude the text
encoder. Bold indicates the highest AUROC in each
classification column.}
\resizebox{\textwidth}{!}{
\begin{tabular}{l c ccc | cc | cc}
\toprule
\textbf{Method} & \textbf{Params} & \textbf{FLOPS} & \textbf{VRAM} & \textbf{Throughput} & \multicolumn{2}{c|}{\textbf{Zero-shot (AUC \%)}} & \multicolumn{2}{c}{\textbf{Supervised (AUC \%)}} \\
 & \textbf{(M)} & \textbf{(GFLOPs)} & \textbf{(GB)} & \textbf{(voxels/s)} & \textbf{Abnormality} & \textbf{Disease} & \textbf{Abnormality} & \textbf{Disease} \\
\midrule
CT-CLIP \cite{hamamci2026generalist} & 194.0 & 366.3 & 8.95 & $1.90{\times}10^{9}$ & 54.6 & 64.3 & 59.9 & 62.7 \\
fVLM \cite{shui2025large} & 99.2 & 1381.3 & 3.25 & $9.48{\times}10^{8}$ & 53.2 & 65.1 & 71.5 & 77.0 \\
HLIP \cite{zhao2026towards} & 94.3 & 972.0 & 2.51 & $3.60{\times}10^{9}$ & 68.0 & 74.7 & 67.2 & 74.2 \\
Merlin \cite{blankemeier2026merlin} & 121.9 & 2658.4 & 12.50 & $6.16{\times}10^{8}$ & 66.8 & 65.4 & 71.0 & 79.5 \\
SPECTRE \cite{claessens2026scaling} & 408.4 & 4482.3 & 7.29 & $4.17{\times}10^{8}$ & 60.2 & 45.1 & 71.9 & 79.7 \\
\midrule
\textbf{AG-VLM} & 99.4 & 1441.2 & 6.93 & $4.06{\times}10^{8}$ & \textbf{68.1} & \textbf{76.7} & \textbf{73.2} & \textbf{80.0} \\
\bottomrule
\end{tabular}
}
\label{tab:main_results}
\end{table*}

\noindent
\textbf{Training objective.} A frozen BiomedBERT encoder and a trainable linear projection produce normalized text embeddings $\mathbf{u}_k$ from organ-specific report sentences.
For each organ, we apply a SigLIP-style loss~\cite{zhai2023sigmoid} to all image--text pairs in a batch of $b$ studies:
\begin{equation}
\begin{aligned}
  \mathcal{L}_{\mathrm{text}}
    &=\sum_k\frac{1}{b^2}\sum_{j,l=1}^{b}
      \ell_{\mathrm{BCE}}(S_k^{jl},y_k^{jl}),\\
  S_k^{jl}&=\exp(\tau)\langle\mathbf{e}_k^j,\mathbf{u}_k^l\rangle.
\end{aligned}
\label{eq:text-objective}
\end{equation}
Here, $\ell_{\mathrm{BCE}}$ takes logits and $\tau$ is a learned log-scale.
A pair is positive if it comes from the same study or both studies are normal for organ $k$, avoiding false negatives between normal organs.
Organs cut by the field of view are excluded from alignment.
Training combines this objective with anatomy Dice loss and token-affinity binary cross-entropy; the anatomy head receives only Dice gradients.
Appendix~\ref{appendix:arch} details the supervision and readout.

\section{Experimental setup}

\subsection{Dataset} 

\noindent
\textbf{Pre-training.} For training and evaluation, we utilize two 3D abdominal CT datasets paired with clinical radiology reports, encompassing 49,662 volumetric scans in total: CancerVerse~\citep{li2026cancerverse} (24,168 scans across 13,863 patients) and Merlin~\citep{blankemeier2026merlin, bassi2026merlin} (25,494 scans). Overall, our combined training set comprises 44,537 scans, integrating CancerVerse with the Merlin training split (20,369 scans). Evaluation is conducted strictly on Merlin's test set of 5,125 scans. 

\noindent
\textbf{Downstream tasks.} To evaluate downstream tasks, we use two publicly available datasets, including in-distribution AMOS-CT \cite{ji2022amos}, and out-of-distribution, GEPAR3D \cite{szczepanski2025gepar3d}.

\subsection{Implementation details} We resample CT volumes to $1.5$\,mm isotropic voxel spacing, clip intensities to $[-1000,1000]$ Hounsfield Units (HU), and linearly scale them to $[0,1]$. Volumes are cropped to at most $320\times256\times320$ voxels, using random crops during training and center crops during evaluation. Training augmentation includes independent flips along each spatial axis with probability $0.5$. AG-VLM uses Mamba-2 backbone, blocks with a token dimension of 512 and an organ embedding dimension of 512. We train using AdamW for 40 epochs, with an effective batch size of 40, a learning rate of 1e-4, and weight decay of 5e-2. We train AG-VLM and baseline methods with 4 $\times$ NVIDIA H100 94 GB VRAM. Additional implementation details are provided in Appendix~\ref{appendix:arch}.

\subsection{Evaluation details}

\begin{figure*}[t]
    \centering
    \includegraphics[width=1\linewidth]{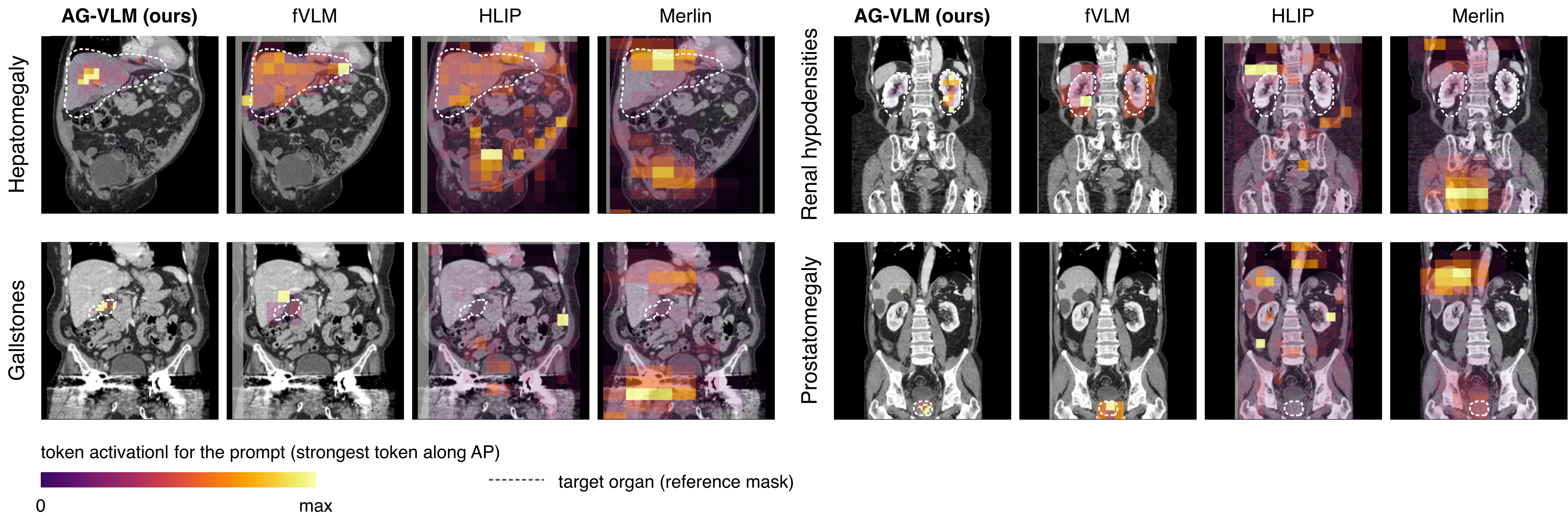}
    \caption{\textbf{Qualitative attribution of zero-shot finding scores.}
For each finding, we compare token-level score contributions
from AG-VLM, fVLM$^{\dagger}$, HLIP, and Merlin.
Heatmaps show the strongest token activation along the
anterior--posterior axis, overlaid on coronal CT views.
Dashed contours denote target-organ silhouettes from
reference masks for visual comparison.
In the illustrated cases, AG-VLM exhibits more anatomically
focused score contributions, while the competing methods
also assign contributions to regions outside the target organs.
$^{\dagger}$fVLM requires externally generated organ segmentation
masks as additional input; AG-VLM predicts anatomy internally.}
  \label{fig:attribution_examples}
\end{figure*}

\noindent
\textbf{Metrics.} We report the area under the receiver operating characteristic
curve (AUC) for both abnormality detection and disease
classification under zero-shot and supervised evaluation, and the Dice similarity coefficient (DSC) for semantic segmentation. We assess computational efficiency via floating-point operations (FLOPs), peak GPU memory usage (VRAM), and throughput in voxels per second.

\noindent
\textbf{Evaluation protocol.} We evaluate classification on the Merlin test set. Merlin test masks label abdominal structures, so all models are compared on the common panel of 19 organs and 30 findings, keeping only units with at least 20 positives. In the zero-shot setting, encoders are frozen; each study is represented by a study-level embedding and, for organ-grounded models, organ-pooled embeddings. Abnormality is scored from one negative prompt and an organ-specific positive prompt ensemble using a logit-scaled softmax over the maximum positive cosine. Disease is scored as the mean presence cosine minus the mean absence cosine. In the supervised setting, encoders are frozen, embeddings are standardized, and a balanced logistic-regression probe is trained with 5-fold stratified cross-validation. All methods share the same prompts, units, masks, and splits.

\noindent
\textbf{Efficiency.} Parameter counts exclude the text encoder. GFLOPs are measured per study with a PyTorch FLOP counter; custom state-space kernels are not intercepted, so the AG-VLM value is a lower bound. Peak VRAM and throughput are measured encode-only on preprocessed inputs at batch size 8 on an H100 with bf16+TF32.

\noindent
\textbf{Anatomical probing.} We fine-tune each pretrained encoder with a lightweight decoder head on the target dataset. We report macro DSC over 16 AMOS organs and 33 GEPAR3D structures.

\noindent
\textbf{Statistical significance.} Statistical significance was assessed with the two-sided Wilcoxon–Mann–Whitney $U$ test on per-unit AUROC. 

\subsection{Zero-shot classification}

We assess the cross-modal alignment of our scan representations through zero-shot abnormality and disease classification on the Merlin abdominal CT test set \cite{blankemeier2026merlin}. Unlike linear probing or end-to-end fine-tuning, zero-shot evaluation directly measures whether visual features are semantically grounded in the text embedding space without relying on task-specific supervision. We score organ abnormalities through a logit-scaled softmax between a negative prompt cosine and the max cosine of an organ-specific positive ensemble, and score diseases as the mean presence-minus-absence ensemble cosine difference. We report the mean AUROC over 19 organs and 30 findings using study-level embeddings, alongside organ-pooled views for organ-grounded models. We compare AG-VLM with several MedVLM-based baselines, including Merlin \cite{blankemeier2026merlin}, fVLM \cite{shui2025large}, HLIP \cite{zhao2026towards}, SPECTRE \cite{claessens2026scaling}, and CT-CLIP \cite{hamamci2026generalist}. As shown in Table~\ref{tab:main_results}, AG-VLM achieves
the highest mean zero-shot AUROC among the evaluated models,
reaching 68.1\% for abnormality classification and 76.7\%
for disease classification. On abnormalities, AG-VLM performs
similarly to HLIP (68.0\%) and exceeds Merlin (66.8\%) by
1.3 percentage points. The advantage is more pronounced
for disease classification, where AG-VLM improves over
HLIP, the strongest baseline, by 2.0 points and over Merlin
by 11.3 points. These results show stronger disease-level
discrimination under the evaluated zero-shot protocol,
alongside a marginal improvement in organ-level
abnormality classification. AG-VLM achieves 73.2\% and 80.0\%
AUROC for abnormality and disease classification, respectively,
exceeding the strongest baseline, SPECTRE, by 1.3 and
0.3 points. Thus, AG-VLM attains the highest reported
AUROC across all four settings. The improvements of AG-VLM in Table~\ref{tab:main_results} are statistically significant ($p < 0.05$) over all baselines, except HLIP on zero-shot abnormality and SPECTRE on supervised disease, where differences are not significant.  

\subsection{Where does the evidence for a finding come from?} 

A zero-shot classifier can be right for the wrong reasons: a scan embedding may score \emph{splenomegaly} from body habitus or from the liver rather than from the spleen.

\begin{figure}[h]
    \centering
    \includegraphics[width=1\linewidth]{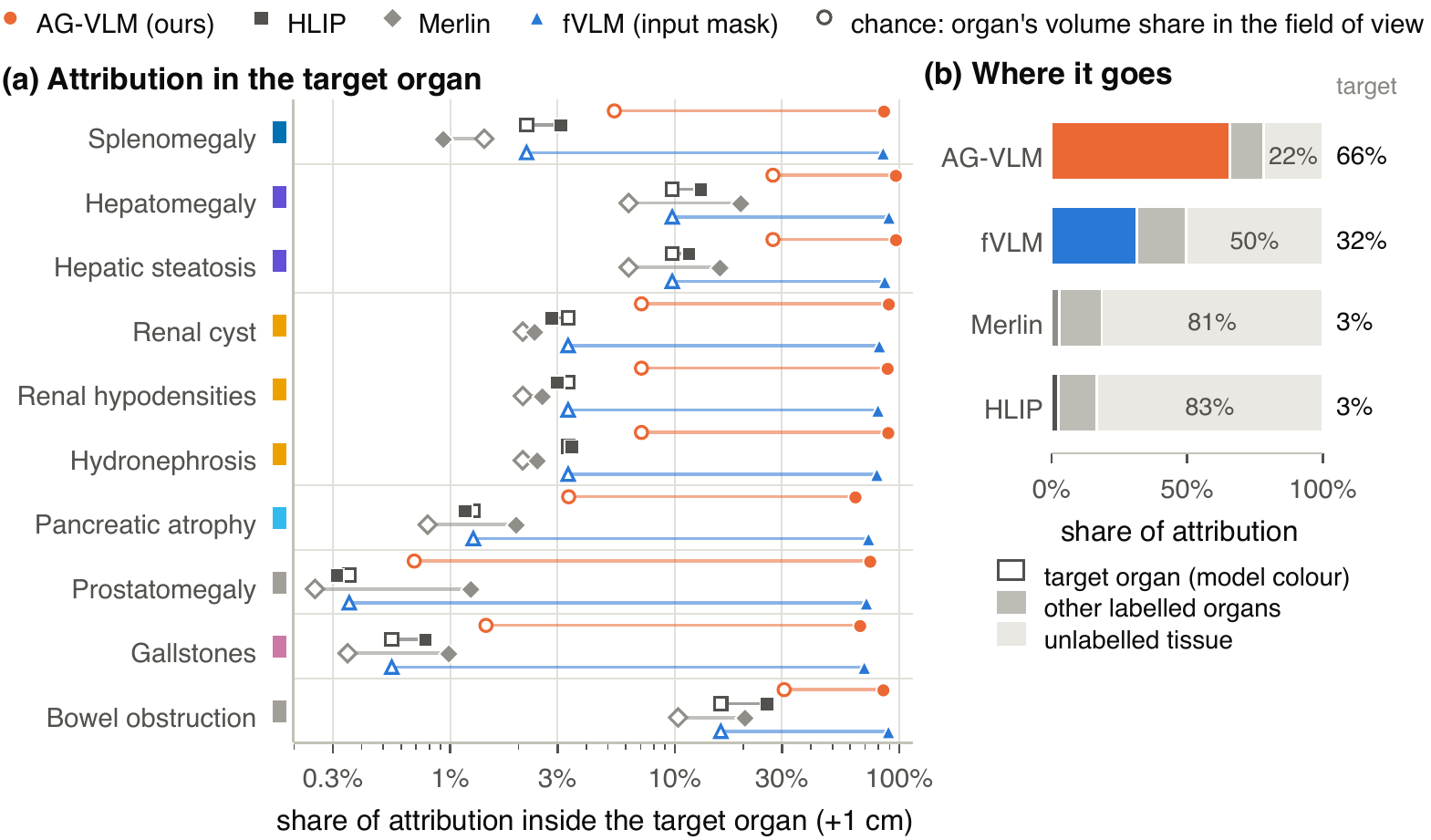}
    \caption{\textbf{Which tokens carry the score of a disease prompt.} (a)~Per finding, the share of the absolute token activation within 1\,cm of the target organ and its chance level, the organ's share of the volume covered by the model's tokens.
  (b)~Where the activation goes, averaged over the findings.}

    \label{fig:token_attribution}
\end{figure}

We therefore measure which visual tokens carry the score of a disease prompt in AG-VLM and in the two next best competitors, HLIP and Merlin, on Merlin test scans. In each model, the image embedding is a sum of per-token terms and a token-free term, so the zero-shot score of a finding, the presence-minus-absence margin of the evaluation protocol, splits exactly into token activations, $s_d=\sum_i a_i+a_0$, without gradients or perturbations: through the readout of the finding's organ in AG-VLM, as a class activation map in Merlin, and through the direct contributions of all attention layers in HLIP. 
Figure~\ref{fig:token_attribution} summarizes this quantitative attribution across findings on the Merlin test set, comparing how much absolute token activation concentrates within 1\,cm of the target organ relative to chance (a) and where activations fall on average (b), confirming that AG-VLM allocates a larger share of its score to the target anatomy than competing baselines. 
Figure~\ref{fig:attribution_examples} shows qualitative examples
for hepatic steatosis, hepatomegaly, gallstones, and renal cyst
on Merlin test scans. For visualization, we project the strongest
token activation along the anterior--posterior axis onto a
coronal view; dashed contours indicate target-organ silhouettes
derived from reference masks. In these examples, AG-VLM's
strongest score contributions are concentrated within the
corresponding liver, gallbladder, or kidney regions, whereas
HLIP and Merlin exhibit additional responses outside the
target organs. These examples qualitatively illustrate the
anatomical specificity of AG-VLM's zero-shot readout.

\subsection{Probing anatomical transferability}

\begin{table}[h]
\centering
\small
\caption{\textbf{Probing anatomical transferability through
segmentation.} AMOS-CT is in-domain and GEPAR3D
is out-of-distribution relative to AG-VLM's pretraining
distribution. We report the DSC. Bold indicates the highest DSC on each dataset.}
\begin{tabular}{l c c}
\toprule
\textbf{Method}
& \textbf{AMOS-CT \cite{ji2022amos}}
& \textbf{GEPAR3D \cite{szczepanski2025gepar3d}} \\
\midrule
CT-CLIP \cite{hamamci2026generalist} & 39.0 & 51.1 \\
HLIP \cite{zhao2026towards} & 44.6 & 46.7 \\
fVLM \cite{shui2025large} & 40.8 & 47.3 \\
Merlin \cite{blankemeier2026merlin} & 36.0 & 35.6 \\
SPECTRE \cite{claessens2026scaling}
& 34.5 & \textbf{53.7} \\
\midrule
\textbf{AG-VLM} & \textbf{49.4} & 48.1 \\
\bottomrule
\end{tabular}
\label{tab:segmentation_probe}
\end{table}

We investigate whether AG-VLM can support dense anatomical
prediction with a lightweight decoder. We attach a single-layer
segmentation head to each pretrained visual encoder and jointly
fine-tune the encoder and head on each target dataset. We evaluate
on AMOS-CT and GEPAR3D, representing in-domain and external-domain
downstream tasks relative to AG-VLM's pretraining distribution. Results are presented in Table \ref{tab:segmentation_probe}. AG-VLM achieves the highest DSC on AMOS-CT (49.4\%), exceeding
HLIP, the strongest baseline, by 4.8 points. On GEPAR3D, it
achieves 48.1\% DSC, ranking slightly below CT-CLIP (51.1\%) and  SPECTRE (53.7\%). These results support AG-VLM's ability
to adapt to anatomical segmentation with a single-layer decoder,
including on a dataset outside its pretraining domain.

\subsection{Ablation studies}

We perform ablation studies to investigate the impact of the key components of the AG-VLM models. Specifically, we run five configurations: (1) \textit{Drop} keeps terminal background tokens; (2) \textit{Adaptive} investigates fixed partitioning by using a uniform 16-cubed grid; (3) \textit{Sort} uses a standard raster scan order. (4) \textit{Affinity} tests the token-affinity head by removing it entirely; (5) \textit{Small} measures multi-scale handling by removing the 4-cubed small-organ tier partition. (0) is our AG-VLM model. Table \ref{tab:ablation_studies} presents the quantitative results of our ablation studies on the Merlin test set for zero-shot classification of diseases and abnormalities. Table~\ref{tab:ablation_studies} shows that the full AG-VLM
achieves the highest AUROC for both abnormality and disease
classification, with every ablated configuration performing
below the complete model. Removing the token-affinity head
(configuration~4) causes the largest degradation, reducing
abnormality and disease AUROC by 6.9 and 8.6 percentage
points, respectively. Retaining terminal background tokens
(configuration~1) reduces performance by 3.6 and 3.2 points,
supporting the benefit of excluding background tokens from
the organ-wise sequence. Adaptive patching and anatomical ordering provide smaller,
consistent gains across both tasks. Replacing adaptive
partitioning with a uniform $16^3$ grid reduces abnormality
and disease AUROC by 0.9 and 1.0 points, respectively,
while replacing anatomical sorting with raster ordering
reduces them by 0.7 and 1.2 points. Removing the $4^3$
small-organ tier decreases abnormality AUROC by 0.6 points
and disease AUROC by 3.0 points, suggesting that the finest
partitioning tier is particularly beneficial for disease
discrimination. Together, these comparisons support the
contribution of anatomical guidance, background exclusion,
and variable-resolution processing to the full model's
classification performance.

\begin{table}[t]
  \centering
  \small
  \caption{\textbf{Ablation of AG-VLM components on the Merlin
test set.} We report mean AUROC (\%; higher is better) for
zero-shot abnormality and disease classification.
\emph{Drop}: background-token removal;
\emph{Adaptive}: variable-resolution patching;
\emph{Sort}: anatomical token ordering;
\emph{Affinity}: token-affinity head;
\emph{Small}: $4^3$ small-organ partitioning tier.
\cmark{} and \xmark{} indicate enabled and disabled
components, respectively. Configuration~0 is the full
AG-VLM; each subsequent configuration disables one component.}
  \label{tab:ablation_studies}
  \begin{tabular}{l c c c c c c c}
    \toprule
    \multirow{2}{*}{\textbf{No.}} & \multicolumn{5}{c}{\textbf{Configurations}} & \multicolumn{2}{c}{\textbf{AUROC}} \\
    \cmidrule(lr){2-6} \cmidrule(lr){7-8}
    & \rotatebox{90}{Drop} 
    & \rotatebox{90}{Adaptive} 
    & \rotatebox{90}{Sort} 
    & \rotatebox{90}{Affinity} 
    & \rotatebox{90}{Small} 
    & \textbf{Abnormality} & \textbf{Disease} \\
    \midrule
    0 & \cmark & \cmark & \cmark & \cmark & \cmark & \textbf{68.1} & \textbf{76.7} \\ \midrule
    1 & \xmark & \cmark & \cmark & \cmark & \cmark & 64.5 & 73.5 \\
    2 & \cmark & \xmark & \cmark & \cmark & \cmark & 67.2 & 75.7 \\
    3 & \cmark & \cmark & \xmark & \cmark & \cmark & 67.4 & 75.5 \\
    4 & \cmark & \cmark & \cmark & \xmark & \cmark & 61.2 & 68.1  \\
    5 & \cmark & \cmark & \cmark & \cmark & \xmark & 67.5 & 73.7  \\
    \bottomrule % typo prevention fix: \bottomrule
  \end{tabular}
\end{table}

\section{Conclusion}

We introduce AG-VLM, which integrates anatomy prediction,
adaptive patching, anatomical token sorting, and
anatomy-guided readout within a single volumetric VLM,
without requiring an external segmenter at inference.
On the Merlin benchmark, AG-VLM achieves the highest mean
AUROC among the evaluated models across zero-shot and
supervised abnormality and disease classification.
Qualitative attribution further shows that AG-VLM
concentrates finding-specific score contributions within
the relevant anatomy, with more spatially focused evidence
and fewer off-organ responses than competing VLMs. These observations support anatomically
grounded zero-shot recognition of clinical findings.

\noindent
\textbf{Limitations.} AG-VLM requires segmentation pseudo-labels during training and remains sensitive to errors in its predicted anatomical maps. Missed or misidentified structures can affect token allocation, ordering, and aggregation, particularly for small organs and atypical anatomy.

\noindent
\textbf{Future work.} Future research will investigate uncertainty-aware routing and selective retention of contextual tokens to improve robustness under imperfect anatomical predictions. Extending the anatomical vocabulary and incorporating pathology-aware guidance could improve coverage beyond predefined organs. Further evaluation across institutions, acquisition protocols, and anatomical regions will help establish generalization and characterize the trade-off between computational cost and downstream performance.

\section*{Acknowledgments}

This research was funded in part by National Science Center, Poland 2025/57/B/ST6/03100. We gratefully acknowledge Polish high-performance computing infrastructure PLGrid (HPC Center: ACK Cyfronet AGH) for providing computer facilities and support within computational grant no. PLG/2026/020100.

{
    \small
    \bibliographystyle{ieeenat_fullname}
    \bibliography{main}

@String(CVPR= {IEEE Conf. Comput. Vis. Pattern Recog.})

@String(ICCV= {Int. Conf. Comput. Vis.})

@String(AAAI = {AAAI})

@String(CVPR  = {CVPR})

@String(ICCV  = {ICCV})

@inproceedings{li2026cancerverse,
  title={Cancerverse: A fully open longitudinal and multimodal dataset for multicancer screening},
  author={Li, Wenxuan and Bassi, Pedro RAS and Zhou, Xinze and Wasserthal, Jakob and Hamamci, Ibrahim E and Er, Sezgin and Menze, Bjoern and Akan, Gulhan E and P{\l}otka, Szymon and Prz{\k{a}}do, Jakub and others},
  booktitle={International Conference on Medical Image Computing and Computer-Assisted Intervention},
  pages={77--87},
  year={2026},
  organization={Springer}
}

@article{blankemeier2026merlin,
  title={Merlin: a computed tomography vision--language foundation model and dataset},
  author={Blankemeier, Louis and Kumar, Ashwin and Cohen, Joseph Paul and Liu, Jiaming and Liu, Longchao and Van Veen, Dave and Gardezi, Syed Jamal Safdar and Yu, Hongkun and Paschali, Magdalini and Chen, Zhihong and others},
  journal={Nature},
  volume={652},
  number={8112},
  pages={1318--1328},
  year={2026},
  publisher={Nature Publishing Group UK, London}
}

@inproceedings{bassi2026merlin,
  title={Merlin Plus: A Large-Scale, Multi-Cancer, Image-Mask-Report Dataset},
  author={Bassi, Pedro RAS and Li, Wenxuan and P{\l}otka, Szymon and Honjol, Ruby and Prz{\k{a}}do, Jakub and Zhou, Xinze and Wang, Kang and Yang, Yang and Jensen, Malte and Chaudhari, Akshay S and others},
  booktitle={International Conference on Medical Image Computing and Computer-Assisted Intervention},
  pages={194--204},
  year={2026},
  organization={Springer}
}

@article{gu2023mamba,
  title={Mamba: Linear-time sequence modeling with selective state spaces},
  author={Gu, Albert and Dao, Tri},
  journal={arXiv preprint arXiv:2312.00752},
  year={2023}
}

@inproceedings{guo2025mambairv2,
  title={Mambairv2: Attentive state space restoration},
  author={Guo, Hang and Guo, Yong and Zha, Yaohua and Zhang, Yulun and Li, Wenbo and Dai, Tao and Xia, Shu-Tao and Li, Yawei},
  booktitle={2025 IEEE/CVF conference on computer vision and pattern recognition (CVPR)},
  pages={28124--28133},
  year={2025},
  organization={IEEE}
}

@inproceedings{liu2026mimicking,
  title={Mimicking Radiologists: A Coarse-to-Fine Framework with Structural Sparse Tokens for Dual-LLM Computed Tomography Report Generation},
  author={Liu, Hong and Wei, Dong and Zheng, Yefeng and Wu, Xian and Wang, Liansheng},
  booktitle={European Conference on Computer Vision},
  pages={376--393},
  year={2026},
  organization={Springer}
}

@article{gao2026learning,
  title={Learning Generalizable 3D Medical Image Representations from Mask-Guided Self-Supervision},
  author={Gao, Yunhe and Zhang, Yabin and Wang, Chong and Liu, Jiaming and Varma, Maya and Delbrouck, Jean-Benoit and Chaudhari, Akshay and Langlotz, Curtis},
  journal={arXiv preprint arXiv:2603.13660},
  year={2026}
}

@inproceedings{cao2024bootstrapping,
  title={Bootstrapping chest ct image understanding by distilling knowledge from x-ray expert models},
  author={Cao, Weiwei and Zhang, Jianpeng and Xia, Yingda and Mok, Tony CW and Li, Zi and Ye, Xianghua and Lu, Le and Zheng, Jian and Tang, Yuxing and Zhang, Ling},
  booktitle={2024 IEEE/CVF Conference on Computer Vision and Pattern Recognition (CVPR)},
  pages={11238--11247},
  year={2024},
  organization={IEEE}
}

@article{hamamci2026generalist,
  title={Generalist foundation models from a multimodal dataset for 3D computed tomography},
  author={Hamamci, Ibrahim Ethem and Er, Sezgin and Wang, Chenyu and Almas, Furkan and Simsek, Ayse Gulnihan and Esirgun, Sevval Nil and Dogan, Irem and Durugol, Omer Faruk and Hou, Benjamin and Shit, Suprosanna and others},
  journal={Nature Biomedical Engineering},
  pages={1--19},
  year={2026},
  publisher={Nature Publishing Group UK, London}
}

@inproceedings{rokuss2026voxtell,
  title={Voxtell: Free-text promptable universal 3d medical image segmentation},
  author={Rokuss, Maximilian and Langenberg, Moritz and Kirchhoff, Yannick and Isensee, Fabian and Hamm, Benjamin and Ulrich, Constantin and Regnery, Sebastian and Bauer, Lukas and Katsigiannopulos, Efthimios and Norajitra, Tobias and others},
  booktitle={Proceedings of the IEEE/CVF conference on computer vision and pattern recognition},
  pages={37538--37557},
  year={2026}
}

@article{wang2024enhancing,
  title={Enhancing vision-language models for medical imaging: bridging the 3D gap with innovative slice selection},
  author={Wang, Yuli and Peng, Jian and Dai, Yuwei and Jones, Craig and Sair, Haris and Shen, Jinglai and Loizou, Nicolas and Wu, Jing and Hsu, Wen-Chi and Imami, Maliha and others},
  journal={Advances in Neural Information Processing Systems},
  volume={37},
  pages={99947--99964},
  year={2024}
}

@article{plotka2026mamba,
  title={Mamba goes home: Hierarchical soft mixture-of-experts for 3d medical image segmentation},
  author={P{\l}otka, Szymon and Mert, Gizem and Chrabaszcz, Maciej and Szczurek, Ewa and Sitek, Arkadiusz},
  journal={Advances in Neural Information Processing Systems},
  volume={38},
  pages={97871--97909},
  year={2026}
}

@inproceedings{shui2025large,
  title={Large-scale and fine-grained vision-language pre-training for enhanced ct image understanding},
  author={Shui, Zhongyi and Zhang, Jianpeng and Cao, Weiwei and Wang, Sinuo and Guo, Ruizhe and Lu, Le and Yang, Lin and Ye, Xianghua and Liang, Tingbo and Zhang, Qi and others},
  booktitle={International Conference on Learning Representations},
  volume={2025},
  pages={24094--24107},
  year={2025}
}

@inproceedings{cao2025boosting,
  title={Boosting vision semantic density with anatomy normality modeling for medical vision-language pre-training},
  author={Cao, Weiwei and Zhang, Jianpeng and Shui, Zhongyi and Wang, Sinuo and Chen, Zeli and Li, Xi and Lu, Le and Ye, Xianghua and Zhang, Qi and Liang, Tingbo and others},
  booktitle={Proceedings of the IEEE/CVF International Conference on Computer Vision},
  pages={23041--23050},
  year={2025}
}

@inproceedings{claessens2026scaling,
  title={Scaling self-supervised and cross-modal pretraining for volumetric CT transformers},
  author={Claessens, Cris and Viviers, Christiaan and D'Amicantonio, Giacomo and Bondarev, Egor and van der Sommen, Fons},
  booktitle={Proceedings of the IEEE/CVF conference on computer vision and pattern recognition},
  pages={13636--13647},
  year={2026}
}

@article{bassi2025scaling,
  title={Scaling artificial intelligence for multi-tumor early detection with more reports, fewer masks},
  author={Bassi, Pedro RAS and Zhou, Xinze and Li, Wenxuan and P{\l}otka, Szymon and Chen, Jieneng and Chen, Qi and Zhu, Zheren and Prz{\k{a}}do, Jakub and Hamac{\i}, Ibrahim E and Er, Sezgin and others},
  journal={arXiv preprint arXiv:2510.14803},
  year={2025}
}

@article{zhang2026expert,
  title={An expert-level generalist AI for abdominal CT diagnosis},
  author={Zhang, Qi and Zhang, Jianpeng and Cao, Weiwei and Lu, Zilin and Chang, Wanxing and Ding, Haonan and Chen, Cao and Li, Zhi and Xue, Xing and Wang, Sinuo and others},
  journal={Science},
  volume={393},
  number={6817},
  pages={eaec6129},
  year={2026},
  publisher={American Association for the Advancement of Science}
}

@inproceedings{bassi2025radgpt,
  title={Radgpt: Constructing 3d image-text tumor datasets},
  author={Bassi, Pedro RAS and Yavuz, Mehmet Can and Hamamci, Ibrahim Ethem and Er, Sezgin and Chen, Xiaoxi and Li, Wenxuan and Menze, Bjoern and Decherchi, Sergio and Cavalli, Andrea and Wang, Kang and others},
  booktitle={2025 IEEE/CVF International Conference on Computer Vision (ICCV)},
  pages={23720--23730},
  year={2025},
  organization={IEEE}
}

@article{
zhao2026towards,
title={Towards Scalable Language-Image Pre-training for 3D Medical Imaging},
author={Chenhui Zhao and Yiwei Lyu and Asadur Zaman Chowdury and Edward S Harake and Akhil Kondepudi and Akshay T Rao and Xinhai Hou and Honglak Lee and Todd C Hollon},
journal={Transactions on Machine Learning Research},
issn={2835-8856},
year={2026},
url={https://openreview.net/forum?id=WxHf4EcBWA},
note={}
}

@article{wu2025towards,
  title={Towards generalist foundation model for radiology by leveraging web-scale 2d\&3d medical data},
  author={Wu, Chaoyi and Zhang, Xiaoman and Zhang, Ya and Hui, Hui and Wang, Yanfeng and Xie, Weidi},
  journal={Nature Communications},
  volume={16},
  number={1},
  pages={7866},
  year={2025},
  publisher={Nature Publishing Group UK, London}
}

@inproceedings{
shi2026diseasecentric,
title={Disease-Centric Vision-Language Pretraining with Hybrid Visual Encoding for 3D Computed Tomography},
author={Bowen Shi and Weiwei Cao and Ruifeng Yuan and Wanxing Chang and Wenrui Dai and Hongkai Xiong and Ling Zhang and Jianpeng Zhang},
booktitle={Forty-third International Conference on Machine Learning},
year={2026},
url={https://openreview.net/forum?id=LcSPuepCDU}
}

@inproceedings{radford2021learning,
  title     = {Learning Transferable Visual Models From Natural Language Supervision},
  author    = {Radford, Alec and Kim, Jong Wook and Hallacy, Chris and Ramesh, Aditya and Goh, Gabriel and Agarwal, Sandhini and Sastry, Girish and Askell, Amanda and Mishkin, Pamela and Clark, Jack and Krueger, Gretchen and Sutskever, Ilya},
  booktitle = {Proceedings of the 38th International Conference on Machine Learning},
  pages     = {8748--8763},
  year      = {2021},
  volume    = {139}
}

@inproceedings{zhang2022contrastive,
  title={Contrastive learning of medical visual representations from paired images and text},
  author={Zhang, Yuhao and Jiang, Hang and Miura, Yasuhide and Manning, Christopher D and Langlotz, Curtis P},
  booktitle={Machine learning for healthcare conference},
  pages={2--25},
  year={2022},
  organization={PMLR}
}

@inproceedings{huang2021gloria,
  title={Gloria: A multimodal global-local representation learning framework for label-efficient medical image recognition},
  author={Huang, Shih-Cheng and Shen, Liyue and Lungren, Matthew P and Yeung, Serena},
  booktitle={2021 IEEE/CVF International Conference on Computer Vision (ICCV)},
  pages={3922--3931},
  year={2021},
  organization={IEEE}
}

@inproceedings{wang2022medclip,
  title={Medclip: Contrastive learning from unpaired medical images and text},
  author={Wang, Zifeng and Wu, Zhenbang and Agarwal, Dinesh and Sun, Jimeng},
  booktitle={Proceedings of the 2022 Conference on Empirical Methods in Natural Language Processing},
  pages={3876--3887},
  year={2022}
}

@article{zhang2023biomedclip,
  title={Biomedclip: a multimodal biomedical foundation model pretrained from fifteen million scientific image-text pairs},
  author={Zhang, Sheng and Xu, Yanbo and Usuyama, Naoto and Xu, Hanwen and Bagga, Jaspreet and Tinn, Robert and Preston, Sam and Rao, Rajesh and Wei, Mu and Valluri, Naveen and others},
  journal={arXiv preprint arXiv:2303.00915},
  year={2023}
}

@article{li2023llava,
  title={Llava-med: Training a large language-and-vision assistant for biomedicine in one day},
  author={Li, Chunyuan and Wong, Cliff and Zhang, Sheng and Usuyama, Naoto and Liu, Haotian and Yang, Jianwei and Naumann, Tristan and Poon, Hoifung and Gao, Jianfeng},
  journal={Advances in neural information processing systems},
  volume={36},
  pages={28541--28564},
  year={2023}
}

@inproceedings{moor2023med,
  title={Med-flamingo: a multimodal medical few-shot learner},
  author={Moor, Michael and Huang, Qian and Wu, Shirley and Yasunaga, Michihiro and Dalmia, Yash and Leskovec, Jure and Zakka, Cyril and Reis, Eduardo Pontes and Rajpurkar, Pranav},
  booktitle={Machine learning for health (ML4H)},
  pages={353--367},
  year={2023},
  organization={PMLR}
}

@article{sellergren2025medgemma,
  title     = {An open vision-language model for diverse medical applications},
  author    = {Sellergren, Andrew and others},
  volume    = {32},
  number    = {10},
  journal   = {Nature Medicine},
  publisher = {Springer Science and Business Media LLC},
  year      = {2026},
  month     = oct,
  pages     = {3695--3704},
  doi       = {10.1038/s41591-026-04626-w},
  url       = {https://doi.org/10.1038/s41591-026-04626-w}
}

@article{bai2024m3d,
  title={M3d: Advancing 3d medical image analysis with multi-modal large language models},
  author={Bai, Fan and Du, Yuxin and Huang, Tiejun and Meng, Max Q-H and Zhao, Bo},
  journal={arXiv preprint arXiv:2404.00578},
  year={2024}
}

@article{lin2024ct,
  title={Ct-glip: 3d grounded language-image pretraining with ct scans and radiology reports for full-body scenarios},
  author={Lin, Jingyang and Xia, Yingda and Zhang, Jianpeng and Yan, Ke and Cao, Kai and Lu, Le and Luo, Jiebo and Zhang, Ling},
  journal={arXiv preprint arXiv:2404.15272},
  year={2024}
}

@article{dosovitskiy2020image,
  title={An image is worth 16x16 words: Transformers for image recognition at scale},
  author={Dosovitskiy, Alexey},
  journal={arXiv preprint arXiv:2010.11929},
  year={2020}
}

@misc{xing2024segmambalongrangesequentialmodeling,
      title={SegMamba: Long-range Sequential Modeling Mamba For 3D Medical Image Segmentation}, 
      author={Zhaohu Xing and Tian Ye and Yijun Yang and Guang Liu and Lei Zhu},
      year={2024},
      eprint={2401.13560},
      archivePrefix={arXiv},
      primaryClass={cs.CV},
      url={https://arxiv.org/abs/2401.13560}, 
}

@inproceedings{plotka2024swin,
  title={Swin smt: Global sequential modeling for enhancing 3d medical image segmentation},
  author={P{\l}otka, Szymon and Chrabaszcz, Maciej and Biecek, Przemyslaw},
  booktitle={International Conference on Medical Image Computing and Computer-Assisted Intervention},
  pages={689--698},
  year={2024},
  organization={Springer}
}

@article{wasserthal2023totalsegmentator,
  title={TotalSegmentator: robust segmentation of 104 anatomic structures in CT images},
  author={Wasserthal, Jakob and Breit, Hanns-Christian and Meyer, Manfred T and Pradella, Maurice and Hinck, Daniel and Sauter, Alexander W and Heye, Tobias and Boll, Daniel T and Cyriac, Joshy and Yang, Shan and others},
  journal={Radiology: Artificial Intelligence},
  volume={5},
  number={5},
  pages={e230024},
  year={2023},
  publisher={Radiological Society of North America}
}

@inproceedings{lei2026versatile,
  title={Versatile vision-language model for 3D computed tomography},
  author={Lei, Jiayu and Fan, Ziqing and Zhang, Yanyong and Xie, Weidi and Zhang, Ya and Wang, Yanfeng},
  booktitle={Proceedings of the AAAI Conference on Artificial Intelligence},
  volume={40},
  number={8},
  pages={5945--5954},
  year={2026}
}

@article{zhao2025large,
  title={Large-vocabulary segmentation for medical images with text prompts},
  author={Zhao, Ziheng and Zhang, Yao and Wu, Chaoyi and Zhang, Xiaoman and Zhou, Xiao and Zhang, Ya and Wang, Yanfeng and Xie, Weidi},
  journal={NPJ Digital Medicine},
  volume={8},
  number={1},
  pages={566},
  year={2025},
  publisher={Nature Publishing Group UK, London}
}

@article{yamamoto2026totalfm,
  title={TotalFM: an organ-separated framework for 3D-CT vision foundation models},
  author={Yamamoto, Kohei and Kikuchi, Tomohiro},
  journal={arXiv e-prints},
  pages={arXiv--2601},
  year={2026}
}

@article{li2025medvista3d,
  title={Medvista3d: Vision-language modeling for reducing diagnostic errors in 3d ct disease detection, understanding and reporting},
  author={Li, Yuheng and Chen, Yenho and Lai, Yuxiang and Zhong, Jike and Wildman, Vanessa and Yang, Xiaofeng},
  journal={arXiv preprint arXiv:2509.03800},
  year={2025}
}

@article{wang2026asap,
  title={ASAP: Advancing Medical Volumetric Representation Learning with Anatomy-aware Semantically-adaptive Pre-training},
  author={Wang, Rongsheng and Tang, Fenghe and Jiang, Zihang and Li, Yingtai and Zhang, Xu and Lai, Haoran and Ma, Wenxin and Wei, Wei and He, Zhiyang and Tao, Xiaodong and others},
  journal={arXiv preprint arXiv:2606.00602},
  year={2026}
}

@article{kenia2026anatomy,
  title={Anatomy Contextualized Adaptation of CT Foundation Models},
  author={Kenia, Roshan and McNamara, Stephanie L and Lotter, William},
  journal={arXiv preprint arXiv:2607.27154},
  year={2026}
}

@article{khlaut2026jolia,
  title={Jolia: Concept-Level Vision-Language Alignment for 3D CT Contrastive Learning},
  author={Khlaut, Julien and Corbi{\`e}re, Charles and Callard, Baptiste and Prat, Amaury and Butsanets, Leo and Saporta, Antoine and Danielou, Th{\'e}o and Machado, Leo and Floch, Korentin Le and Boeken, Tom and others},
  journal={arXiv preprint arXiv:2606.24570},
  year={2026}
}

@inproceedings{li2024anatomask,
  title={Anatomask: Enhancing medical image segmentation with reconstruction-guided self-masking},
  author={Li, Yuheng and Luan, Tianyu and Wu, Yizhou and Pan, Shaoyan and Chen, Yenho and Yang, Xiaofeng},
  booktitle={European Conference on Computer Vision},
  pages={146--163},
  year={2024},
  organization={Springer}
}

@inproceedings{jeon2025teaching,
  title={Teaching ai the anatomy behind the scan: Addressing anatomical flaws in medical image segmentation with learnable prior},
  author={Jeon, Young Seok and Yang, Hongfei and Fu, Huazhu and Feng, Mengling},
  booktitle={2025 IEEE/CVF International Conference on Computer Vision (ICCV)},
  pages={24024--24033},
  year={2025},
  organization={IEEE}
}

@inproceedings{zhai2023sigmoid,
  title={Sigmoid loss for language image pre-training},
  author={Zhai, Xiaohua and Mustafa, Basil and Kolesnikov, Alexander and Beyer, Lucas},
  booktitle={2023 IEEE/CVF International Conference on Computer Vision (ICCV)},
  pages={11941--11952},
  year={2023},
  organization={IEEE}
}

@article{vaswani2017attention,
  title={Attention is all you need},
  author={Vaswani, Ashish and Shazeer, Noam and Parmar, Niki and Uszkoreit, Jakob and Jones, Llion and Gomez, Aidan N and Kaiser, {\L}ukasz and Polosukhin, Illia},
  journal={Advances in neural information processing systems},
  volume={30},
  year={2017}
}

@book{morton1966computer,
  title={A computer oriented geodetic data base and a new technique in file sequencing},
  author={Morton, Guy M},
  year={1966},
  publisher={International Business Machines Company}
}

@article{ji2022amos,
  title={Amos: A large-scale abdominal multi-organ benchmark for versatile medical image segmentation},
  author={Ji, Yuanfeng and Bai, Haotian and Ge, Chongjian and Yang, Jie and Zhu, Ye and Zhang, Ruimao and Li, Zhen and Zhanng, Lingyan and Ma, Wanling and Wan, Xiang and others},
  journal={Advances in neural information processing systems},
  volume={35},
  pages={36722--36732},
  year={2022}
}

@inproceedings{szczepanski2025gepar3d,
  title={Gepar3D: geometry prior-assisted learning for 3D tooth segmentation},
  author={Szczepa{\'n}ski, Tomasz and P{\l}otka, Szymon and Grzeszczyk, Michal K and Adamowicz, Arleta and Fudalej, Piotr and Korzeniowski, Przemys{\l}aw and Trzci{\'n}ski, Tomasz and Sitek, Arkadiusz},
  booktitle={International Conference on Medical Image Computing and Computer-Assisted Intervention},
  pages={218--228},
  year={2025},
  organization={Springer}
}

@article{xing2025segmamba,
  title={Segmamba-v2: Long-range sequential modeling mamba for general 3d medical image segmentation},
  author={Xing, Zhaohu and Ye, Tian and Yang, Yijun and Cai, Du and Gai, Baowen and Wu, Xiao-Jian and Gao, Feng and Zhu, Lei},
  journal={IEEE Transactions on Medical Imaging},
  year={2025},
  publisher={IEEE}
}

@inproceedings{
plotka2026anatomyactivated,
title={Anatomy-Activated Mixture-of-Experts for 3D Medical Vision-Language Pre-training},
author={Szymon Plotka and Gizem Mert and Pedro R. A. S. Bassi and Wenxuan Li and Zongwei Zhou and Anna M Marcinkiewicz and Wiktoria Roma{\'n}czyk and Jaros{\l}aw B. {\'C}wik{\l}a and {\L}ukasz Struski and Ewa Szczurek and Jacek Tabor and Arkadiusz Sitek},
booktitle={The Fortieth Annual Conference on Neural Information Processing Systems},
year={2026},
}

@article{mert2026multimodal,
  title={Multimodal Hierarchical Mixture-of-Experts for 3D Medical Vision-Language Modeling},
  author={Mert, Gizem and P{\l}otka, Szymon and Bassi, Pedro RAS and Li, Wenxuan and Zhou, Zongwei and {\'C}wik{\l}a, Jaros{\l}aw B and Sitek, Arkadiusz and Szczurek, Ewa},
  journal={arXiv preprint arXiv:2611.08185},
  year={2026}
}
}

\clearpage
\appendix

\section*{\LARGE Supplementary material}

\section{Preliminaries}
\label{appendix:preliminaries}
\label{appendix:prelimiaries}

\subsection{Volumetric images and organ-specific reports}

We consider volumetric medical images paired with textual radiology reports. Let $X \in \mathbb{R}^{1 \times D \times H \times W}$ denote a three-dimensional CT volume, where $v_i$ denotes the intensity of voxel $i$, and let $R$ denote its associated free-text report. A structured report can be obtained by decomposing $R$ into organ-specific descriptions. We denote the resulting set of organ--finding tuples by
\[
\mathcal{R} = \{(o_k, r_k)\}_{k=1}^{K},
\]
where $o_k$ denotes an anatomical structure and $r_k$ denotes the corresponding textual finding. During training, anatomical information may additionally be available in the form of organ segmentation masks. We denote the collection of masks by
\[
\mathcal{M} = \{M_k\}_{k=1}^{K},
\]
where $M_k \in \{0,1\}^{D \times H \times W}$ specifies the spatial extent of organ $o_k$. In our setting, these masks are generated automatically using TotalSegmentator and are available only during training. Details of structured reports and organ masks are provided in Appendix~\ref{appendix:data}.

CT volumes and their corresponding organ segmentation masks are three-dimensional voxel grids and are therefore associated with voxel spacing $\boldsymbol{\delta}=(\delta_d,\delta_h,\delta_w)$, measured in millimeters. The physical extent of a patch consequently depends on the voxel spacing and its size in voxel coordinates $(P_d,P_h,P_w)$, yielding a physical extent of $(P_d\delta_d,\;P_h\delta_h,\;P_w\delta_w)$. We use isotropic spacing of $1.5$ mm along all three dimensions.

\subsection{Transformers and state-space models}

In Transformer architectures~\cite{vaswani2017attention}, self-attention computes $\mathrm{softmax}(\mathbf{Q}\mathbf{K}^\top/\sqrt{d_k})\mathbf{V}$, where $\mathbf{Q}$, $\mathbf{K}$, and $\mathbf{V}$ are linear projections of the input sequence. Every token gets a global receptive field, but time and memory scale as $\mathcal{O}(L^2)$, which is prohibitive for high-resolution volumes. Attention is also permutation-equivariant, so position must be injected explicitly.

SSMs map an input sequence to an output sequence through a latent state $\mathbf{s}_l \in \mathbb{R}^{n}$:
\[
\mathbf{s}_l = \bar{\mathbf{A}}\,\mathbf{s}_{l-1} + \bar{\mathbf{B}}\,\mathbf{x}_l, \qquad
\mathbf{y}_l = \mathbf{C}\,\mathbf{s}_l,
\]
where $(\bar{\mathbf{A}},\bar{\mathbf{B}})$ is a discretization of $(\mathbf{A},\mathbf{B})$ with step size $\Delta$. Mamba~\cite{gu2023mamba} makes $\mathbf{B}$, $\mathbf{C}$, and $\Delta$ functions of $\mathbf{x}_l$, letting the state keep or discard information depending on content, with computation being $\mathcal{O}(L)$. However, the fixed-size recurrent state makes the representation of each token dependent on the sequence order, making the choice of volume serialization an important factor in determining how spatial information is propagated.

\subsection{Volume-to-sequence serialization}

Both Transformers and state-space models operate on sequences of tokens and therefore require a volumetric input to be serialized. While self-attention is permutation-equivariant and can explicitly model interactions between arbitrary token pairs, SSMs process tokens sequentially, making their representations dependent on the chosen ordering. Consequently, the serialization strategy plays an important role in preserving spatial relationships within volumetric data.

Consider a medical volume $X \in \mathbb{R}^{1 \times D \times H \times W}$, which is partitioned into non-overlapping 3D patches of size $P_d \times P_h \times P_w$. Each patch is projected into a $d$-dimensional embedding, yielding a sequence of patch tokens
\[
\mathbf{X} = [\mathbf{x}_1, \dots, \mathbf{x}_L] \in \mathbb{R}^{L \times d},
\]
where $L$ denotes the total number of patches.

A standard approach uses raster-scan ordering. We use zero-based grid coordinates and let $\rho$ denote the resulting zero-based sequence index; the corresponding token is $\mathbf{x}_{1+\rho(d,h,w)}$. Let $N_d, N_h, N_w$ denote the number of patches along each spatial dimension, such that $L=N_dN_hN_w$. The mapping from grid coordinates $(d,h,w)$ to a linear index is given by
\[
\rho(d,h,w) = d(N_h N_w) + hN_w + w.
\]
This ordering can introduce large sequence distances between physically adjacent patches, particularly along the depth and height axes. For example, patches at $(d,h,w)$ and $(d+1,h,w)$ are separated by exactly $N_hN_w$ positions in the sequence. Consequently, an SSM must propagate information across $N_hN_w$ sequence steps to capture interactions between these neighboring patches.

An alternative approach to volumetric serialization employs space-filling curves. The 3D Morton curve~\cite{morton1966computer}, also known as Z-order, interleaves the binary representations of the three spatial coordinates. Specifically, let $d_j$, $h_j$, and $w_j$ denote the $j$-th binary digits of the corresponding coordinates. The Morton mapping $\mu:\{0,\ldots,2^b-1\}^3\rightarrow\{0,\ldots,2^{3b}-1\}$ is defined as
\[
\mu(d,h,w) =
\sum_{j=0}^{b-1}
\left(
d_j 2^{3j+2}
+ h_j 2^{3j+1}
+ w_j 2^{3j}
\right),
\]
where $b$ is the number of bits used to represent each coordinate. By interleaving the coordinate bits, the Morton curve aims to preserve spatial locality in the resulting one-dimensional ordering, clustering spatially proximate patches within the sequence.

\subsection{Contrastive vision--language alignment}

Given paired volumes and reports, a vision encoder and a text encoder produce one image embedding $\mathbf{a}_i$ per organ and align it with the sentence embedding $\mathbf{u}_j$ of that organ by a contrastive objective. CLIP-style~\cite{radford2021learning} training applies a softmax cross-entropy over the batch, which requires normalization across all pairs. SigLIP~\cite{zhai2023sigmoid} instead treats every pair as an independent binary classification:
\[
\mathcal{L}_{\mathrm{SigLIP}}
=
-\frac{1}{B}\sum_{i=1}^{B}\sum_{j=1}^{B}
\log\sigma\!\big(
y_{ij}\,(\tau\,\mathbf{a}_i^\top\mathbf{u}_j+\beta)
\big),
\]
where $y_{ij}\in\{-1,+1\}$ indicates whether the image and text embeddings form a matching pair, with $+1$ denoting a positive pair and $-1$ a negative pair. Here, $B$ denotes the batch size, while $\tau$ and $\beta$ are learnable temperature and bias parameters. This formulation removes the softmax normalization across examples and permits independent pairwise supervision. Batch composition still determines the available positive and negative pairs. This distinction is relevant to volumetric medical imaging, where the memory requirements of 3D encoders constrain feasible batch sizes. The organ-specific extension used here is given in Section~\ref{supp:alignment}.

\section{Data and preprocessing}
\label{appendix:data}

\subsection{Pretraining datasets and held-out evaluation}
Table~\ref{supp:tab:data} summarizes the data used in the experiments. Dataset counts below describe the releases used in the main paper, rather than subsequent additions to the public repositories. The pretraining pool contains 44,537 CT volumes: 20,369 non-test Merlin volumes and 24,168 CancerVerse volumes. The 5,125-volume Merlin test partition is reserved for evaluation.

\paragraph{Merlin.}
Merlin~\cite{blankemeier2026merlin} contains 25,494 abdominal and pelvic CT scans from 18,317 patients, collected at Stanford Hospital between 2012 and 2018. Each volume is paired with the findings section of its radiology report. The source dataset retains the series with the largest number of axial slices from each examination and distributes the volumes in NIfTI format. In the experiments described here, 20,369 volumes form the pretraining pool and 5,125 volumes form the held-out test set. This separation distinguishes the size of the public dataset from the number of scans used for learning.

\paragraph{CancerVerse.}
CancerVerse~\cite{li2026cancerverse} is a longitudinal, multimodal resource for multicancer screening, covering the chest, abdomen, and pelvis. The release used here contains 24,168 CT scans from 13,863 patients, acquired at University Hospital Basel, Switzerland, and Medipol University Hospital, T\"urkiye. CT examinations are paired with radiology reports and complemented by pathology results and clinical variables. The dataset additionally provides tumor annotations for 13 cancer types and a verified healthy cohort. We use its CT--report pairs for pretraining; the availability of tumor annotations does not imply that they supervise the organ anatomy head.

\begin{table}[t]
\centering
\small
\caption{\textbf{CT volumes used in this study.} CancerVerse counts refer to the release used for the experiments. The visual anatomy analyses use a subset of the held-out Merlin data, not an additional training split.}
\label{supp:tab:data}
\begin{tabular}{lrrr}
\toprule
Dataset & Total & Pretraining & Test\\
\midrule
Merlin & 25,494 & 20,369 & 5,125\\
CancerVerse & 24,168 & 24,168 & ---\\
\midrule
Combined & 49,662 & 44,537 & 5,125\\
\bottomrule
\end{tabular}
\end{table}

\subsection{Downstream and anatomy-analysis data}
Classification is evaluated on the held-out Merlin test set. The anatomy-coverage analysis summarizes 1,229 Merlin test studies and reports 12 anatomical structures; this analysis should not be interpreted as evaluations of every model organ channel on all 5,125 test volumes. Anatomical references and the associated Merlin resource are described in Merlin Plus~\cite{bassi2026merlin}.
For downstream segmentation, AMOS-CT~\cite{ji2022amos} and GEPAR3D~\cite{szczepanski2025gepar3d} provide the in-domain and external-domain evaluations used in the main paper. The evaluation reports macro Dice over 16 AMOS organs and 33 GEPAR3D structures.

\subsection{Image preprocessing and augmentation}
Volumes are resampled to $1.5$\,mm isotropic voxel spacing. Intensities are clipped to $[-1000,1000]$ Hounsfield units (HU) and linearly scaled to $[0,1]$. During training only, a foreground crop derived from reference masks uses a margin of 20 voxels around the labeled anatomy. A random crop then caps the training volume at $320\times256\times320$ voxels. Evaluation uses a center crop to this cap without the reference-mask foreground-cropping step. Training independently flips each spatial axis with probability $0.5$.
Within a batch, spatial dimensions are padded to the largest extent along each axis and rounded up to a multiple of 32. Image padding is zero after intensity scaling, and segmentation padding uses background label zero. Padding ensures that all four partition tiers tile the padded domain without partial boundary blocks.

\subsection{Structured radiology reports}
Qwen3.8-27B converts free-text reports into organ-specific descriptions associated with the fixed anatomical vocabulary. The resulting organ--finding tuples, rather than a single whole-report embedding, supply the text inputs for organ-level alignment. A frozen BiomedBERT encoder maps each organ description to a sentence representation, followed by a trainable projection and L2 normalization. Organ normality indicators determine which off-diagonal image--text pairs are treated as positives, as specified in Section~\ref{supp:alignment}.

\subsection{Anatomical pseudo-labels}
TotalSegmentator~\cite{wasserthal2023totalsegmentator} generates the reference organ masks used to train the anatomy head and supervise the token-affinity head. These automatically generated masks are anatomical pseudo-labels, not manual tumor annotations. Early training uses reference masks for token-layout construction; later training switches to predicted layouts according to the schedule in Section~\ref{supp:routing}. Evaluation and inference construct the AG-VLM layout from predicted anatomy. Reference contours overlaid in qualitative figures are for comparison and do not constitute inference-time input.

\section{Adaptive Partition: Definition and Properties}
\label{appendix:partition}

This section specifies the adaptive patching rule and establishes its partition and complexity properties.
We separate the anatomical resolution prior from the hierarchical partition it induces.

\subsection{Resolution levels and blocks}

Let $e_0>e_1>\cdots>e_\Lambda$ be dyadic edge lengths,
\begin{equation}
  e_\lambda=e_0\,2^{-\lambda},\qquad \lambda=0,\ldots,\Lambda.
\end{equation}
Our configuration uses $\Lambda=3$ and $(e_0,e_1,e_2,e_3)=(32,16,8,4)$ voxels, corresponding to $(48,24,12,6)$ mm at $1.5$ mm isotropic spacing.
Spatial dimensions are padded to multiples of $e_0$.
The padded voxel domain is
\[
  \mathcal{V}=([0,D)\times[0,H)\times[0,W))\cap\mathbb{Z}^3.
\]
For $\mathbf{z}\in\mathbb{Z}^3$, define
\begin{equation}
\begin{aligned}
  B_{\lambda,\mathbf{z}}
    &=\big(e_\lambda\mathbf{z}+[0,e_\lambda)^3\big)\cap\mathbb{Z}^3,\\
  \mathcal{B}_\lambda
    &=\{B_{\lambda,\mathbf{z}}:B_{\lambda,\mathbf{z}}\subseteq\mathcal{V}\},\\
  \mathcal{B}&=\bigcup_{\lambda=0}^{\Lambda}\mathcal{B}_\lambda.
\end{aligned}
\end{equation}
Write $e(B)=e_\lambda$ for $B\in\mathcal{B}_\lambda$.
At every level, the blocks form a disjoint tiling of $\mathcal{V}$.
For $\lambda<\Lambda$, a block's eight children are
\begin{equation}
\begin{aligned}
  \operatorname{ch}(B_{\lambda,\mathbf{z}})
    &=\{B_{\lambda+1,2\mathbf{z}+\mathbf{b}}:
          \mathbf{b}\in\{0,1\}^3\},\\
  B_{\lambda,\mathbf{z}}
    &=\bigcup_{C\in\operatorname{ch}(B_{\lambda,\mathbf{z}})}C.
\end{aligned}
\label{supp:eq:children}
\end{equation}

\subsection{Anatomy-dependent resolution prior}

Let $c\in\mathcal{B}_\Lambda$ be a finest-resolution cell and let $f(c)$ denote its anatomical label.
At inference, organ presence is determined by thresholding the corresponding channel of $\mathbf{P}_4$ at $0.5$; if multiple organs are present, the lowest positive organ ID defines $f(c)$.
The value is $0$ when no organ is present.
Soft probabilities for all organs remain available to readout.
During training, the source of these labels follows the scheduled transition from reference masks to predictions, including the token-budget fallback described in Appendix~\ref{appendix:arch}.

Let $\mathcal{S}$ contain the designated small structures: adrenal glands, gallbladder, pancreas, and prostate.
For the input intensity $I(v)$ in HU, define
\[
  t(c)=\max_{v\in c}\mathbb{I}[I(v)>-900].
\]
The target edge length for a cell is
\begin{equation}
  q(c)=
  \begin{cases}
    e_3, & f(c)\in\mathcal{S},\\
    e_2, & f(c)>0,\ f(c)\notin\mathcal{S},\\
    e_1, & f(c)=0,\ t(c)=1,\\
    e_0, & \text{otherwise}.
  \end{cases}
\label{supp:eq:cell-resolution}
\end{equation}
After clipping to $[-1000,1000]$ HU and scaling to $[0,1]$, the tissue threshold is $0.05$.
Padded cells have no anatomy and are assigned $q(c)=e_0$.

For any candidate block, its finest required edge length is
\begin{equation}
  e^*(B)=\min_{c\subseteq B}q(c).
  \label{supp:eq:block-requirement}
\end{equation}
Equivalently, the block's tier is determined by whether it contains any small-structure cell, any other labeled anatomical cell, or any tissue cell, in that priority order.
The minimum is conservative: a single cell requiring fine resolution forces subdivision of a coarser containing block.

For nested blocks $B\subseteq B'$, taking the minimum over a larger cell set gives
\begin{equation}
  e^*(B')\leq e^*(B).
  \label{supp:eq:monotone}
\end{equation}
Thus, if a block is admissible, every descendant is admissible: its edge length is no larger and its target edge length is no smaller.
If a block is inadmissible, every ancestor is inadmissible: its edge length is larger while its target edge length cannot increase.

\subsection{Top-down construction}

A block is admissible when
\begin{equation}
  e(B)\leq e^*(B).
  \label{supp:eq:admissible}
\end{equation}
The adaptive partition is the collection of inclusion-maximal admissible blocks:
\begin{equation}
  \mathcal{T}
  =\max_{\subseteq}\{B\in\mathcal{B}:e(B)\leq e^*(B)\}
  =\{\Omega_i\}_{i=1}^{L}.
  \label{supp:eq:partition}
\end{equation}
Here, $\max_{\subseteq}$ denotes maximality under set inclusion.
This definition has an equivalent top-down implementation.
Let $\mathcal{A}_\lambda$ contain reached blocks that require subdivision and $\mathcal{L}_\lambda$ the reached blocks retained as leaves.
Initialize
\begin{equation}
\begin{aligned}
  \mathcal{A}_0&=\{B\in\mathcal{B}_0:e(B)>e^*(B)\},\\
  \mathcal{L}_0&=\mathcal{B}_0\setminus\mathcal{A}_0.
\end{aligned}
\end{equation}
For $0\leq\lambda<\Lambda$, propagate only to children of split blocks:
\begin{equation}
\begin{aligned}
  \mathcal{A}_{\lambda+1}
    &=\bigcup_{B\in\mathcal{A}_\lambda}
      \{C\in\operatorname{ch}(B):e(C)>e^*(C)\},\\
  \mathcal{L}_{\lambda+1}
    &=\bigcup_{B\in\mathcal{A}_\lambda}
      \{C\in\operatorname{ch}(B):e(C)\leq e^*(C)\}.
\end{aligned}
\label{supp:eq:construction}
\end{equation}
The output is $\mathcal{T}=\bigcup_{\lambda=0}^{\Lambda}\mathcal{L}_\lambda$.
Every finest-level block is admissible because $e_\Lambda\leq q(c)$, so $\mathcal{A}_\Lambda=\emptyset$ and recursion terminates.

\subsection{Computational cost}

Anatomical statistics are first reduced onto the finest grid.
Coarser grids reuse these statistics through pooling with kernel size and stride two.
Boolean masks then record the blocks reached and split at each top-down level, propagating splits to their eight children.
For $N=|\mathcal{V}|/e_\Lambda^3$ finest cells, the total number of candidate blocks satisfies
\begin{equation}
  N_{\mathrm{total}}
  =N\sum_{j=0}^{\Lambda}8^{-j}<\frac{8}{7}N.
\end{equation}
Both multilevel aggregation and top-down construction consequently use $\mathcal{O}(N)$ time and memory.
This bound concerns statistics already on the finest-cell grid; obtaining them from a dense voxel volume additionally requires reading that volume.
The output is a compact list of $L\leq N$ block locations and tiers, without embedding all finest-grid cells as tokens.
\subsection{Illustrated construction and token accounting}
Figure~\ref{supp:mech-tokens} applies the construction to one CT study. The uniform 12\,mm comparison contains 26,880 tokens, whereas the adaptive partition contains 11,823 blocks: 1,832 at 6\,mm, 7,611 at 12\,mm, and 2,380 at 24\,mm. No 48\,mm block remains in this example. These are counts before background removal; the final sequence has 6,007 tokens (Section~\ref{appendix:sorting}).
Subdivision follows the finest requirement anywhere inside a block, rather than independently selecting a resolution for every organ voxel. Thus, a small structure may force neighboring unlabeled tissue to be represented by fine blocks as well. The proof above guarantees a complete partition before truncation, not complete anatomical coverage after blocks without an organ label have been removed.

\section{Anatomical Serialization Details}
\label{appendix:sorting}

\subsection{Organ assignment and ordering}

For token block $\Omega_i$, define
\begin{equation}
  a_i=\min\{f(c):c\subseteq\Omega_i,\ f(c)>0\},
\end{equation}
with $a_i=0$ for an empty set.
Using the minimum positive label resolves a boundary token to a single group without expanding the block or modifying the anatomy probabilities used by readout.
Organ vocabulary order, rather than anatomical adjacency or organ size, determines the order of runs:
\begin{equation}
  \nu_i=
  \begin{cases}
    a_i-1, & a_i>0,\\
    K, & a_i=0.
  \end{cases}
\end{equation}
Within each run, tokens follow the Morton code $\mu_i=\mu(s_i)$ of the lower block corner $s_i=(d_i,h_i,w_i)$ in voxel coordinates.
The Morton bit-interleaving definition is given in Section~\ref{appendix:preliminaries}.
Sorting by $(\nu_i,\mu_i)$ defines a permutation $\pi$ from sequence positions to original token indices.
Embedding and positional encoding precede this permutation, so the trunk receives $\tilde{\mathbf{z}}_j=\mathbf{z}_{\pi(j)}$ with physical positions preserved.

\subsection{Unique keys and contiguous runs}

Disjoint blocks have distinct lower corners, and Morton bit-interleaving is injective over the coordinate range represented by its bits.
The Morton keys are therefore unique, making the lexicographic order independent of tie-breaking.
For coordinates represented by 10 bits per axis, $\mu_i<2^{30}$, and the pair can be packed into one integer:
\begin{equation}
  \kappa_i=\nu_i\,2^{30}+\mu_i.
\end{equation}
The coordinate bound is satisfied by the stated ROI cap.
More generally, $b_{\mathrm{coord}}$ bits per axis require a shift of $3b_{\mathrm{coord}}$ bits rather than a fixed 30-bit shift.
The integer type must also accommodate the organ-rank bits.
Sorting these keys takes $\mathcal{O}(L\log L)$ time.

Because organ rank is the primary key, each organ occupies one contiguous interval.
The vocabulary order does not guarantee spatial adjacency between successive organs; Morton order supplies spatial locality within each interval.
All $a_i=0$ blocks form the terminal run, which is removed before sequence modeling.
This includes unlabeled tissue blocks as well as air blocks, and does not depend on their tier.
Figure~\ref{supp:mech-scan} shows the volumetric sequence construction.

\subsection{Illustrated sequence construction}
In the volumetric example (Figure~\ref{supp:mech-scan}), the liver is fragmented into 214 runs under raster ordering and 256 under Morton ordering; the corresponding kidney counts are 128 and 157. Anatomy-first ordering produces one run for each label by construction.
The adaptive partition has 11,823 blocks in this study. Its 5,816 background blocks form a terminal suffix and are removed, leaving 6,007 tokens for the trunk. Dropping the background is a computational and modeling decision, not a claim that unlabeled tissue contains no useful clinical information. Its consequences for coverage are examined in Section~\ref{supp:errors}.

\section{Architecture and Training Details}
\label{appendix:arch}
\label{appendix:implementation_details}

\begin{table}[t]
\centering
\small
\caption{\textbf{AG-VLM configuration and optimization.} Spatial block edges are given in voxels; physical edges assume $1.5$\,mm isotropic spacing.}
\label{supp:tab:configuration}
\begin{tabular}{@{}lr@{}}
\toprule
Parameter & Value\\
\midrule
Organ vocabulary & $K=19$\\
Maximum crop & $320\times256\times320$\\
Stem width / stride & $48$ / $8$\\
Token dimension & $512$\\
Organ-embedding dimension & $512$\\
Bidirectional residual blocks & $18$\\
Block edges & $32,16,8,4$\\
Physical block edges (mm) & $48,24,12,6$\\
Anatomy threshold & $0.5$\\
Routing switch (documented default) & Epoch $25$\\
Optimizer & AdamW\\
Training epochs & $40$\\
Effective batch size & $40$\\
Learning rate & $10^{-4}$\\
Weight decay & $5\times10^{-2}$\\
Training hardware & $4\times$ H100, 94\,GB\\
\bottomrule
\end{tabular}
\end{table}

\subsection{Configuration and padding}

The configuration uses $K=19$ organs, an ROI cap of $320\times256\times320$ voxels, a stem width of $48$, a token width of $d=512$, a trunk depth of $T=18$, and an organ-embedding width of $512$.
A batch is padded to its largest extent along each axis, rounded up to a multiple of $32$, so every tier tiles the volume without partial boundary blocks.
The padded extent is denoted by $(D,H,W)$.
Image padding is $0$, corresponding to air after intensity scaling; segmentation padding is the background label $0$.

\subsection{Shared stem and decoder-free anatomy head}

The convolutional stem produces
\[
  \mathbf{F}\in\mathbb{R}^{C\times D/8\times H/8\times W/8},\qquad C=48.
\]
The same tensor feeds the anatomy head and token embedder.
The anatomy head applies pointwise channel transformations to predict $K$ logits per feature cell, with no spatial upsampling decoder.
Its probabilities are defined by
\begin{equation}
  \mathbf{P}=\sigma\!\left(\operatorname{Upsample}
  (f_{\mathrm{mask}}(\mathbf{F}))\right)
  \in[0,1]^{K\times D\times H\times W}.
\end{equation}
Trilinear upsampling here is an interpolation operation, rather than a learned decoder.
Dice loss compares these probabilities with the training masks.
Average pooling yields the downstream lattice
\begin{equation}
  \thickmuskip=3mu\relax
  \mathbf{P}_4=\operatorname{stopgrad}
  \!\left(\operatorname{AvgPool}_{4^3}(\mathbf{P})\right)
  \in[0,1]^{K\times D/4\times H/4\times W/4}.
\end{equation}
These equations define the full-resolution probabilities conceptually; loss evaluation and pooling can consume them in chunks to avoid retaining the full tensor.
Routing operates on $4^3$-voxel cells, so its resolution does not require a learned voxel-level refinement decoder.
Thresholding supplies hard presence labels, whereas readout uses the soft multi-organ lattice.
The threshold trades token coverage against sequence length, as illustrated in Figure~\ref{supp:anatomy-errors}; it does not guarantee complete organ coverage.

\subsection{Training and inference routing}
\label{supp:routing}

Reference masks supervise the anatomy head throughout training, regardless of which source defines the token layout.
Let $t$ denote the epoch index and $t_{\mathrm{sw}}$ the configured switch epoch, \texttt{predicted\_after\_epoch} (default 25).
For $t<t_{\mathrm{sw}}$, reference masks determine token sizes and anatomical sorting labels.
For $t\geq t_{\mathrm{sw}}$, the model uses its predicted anatomy to construct the layout.
If the predicted token count for a study exceeds the configured \texttt{max\_predicted\_tokens\_per\_}\allowbreak\texttt{study}, that study uses the reference-mask layout instead.
This fallback applies only during training; evaluation and inference always use predicted layouts without reference masks.
The predicted, detached lattice supplies the soft readout prior in both training phases.
At inference, the predicted lattice supplies partition resolution, token labels, and the organ-readout prior, and no reference masks or separate segmentation network are required.
The anatomy head's parameters receive Dice gradients only.
Detachment prevents contrastive gradients from flowing through the predicted spatial prior, including its use in readout.
The shared stem remains trainable through the sampled token features, receiving the downstream representation-learning gradients as well as Dice gradients.
The affinity head is supervised with token-label binary cross-entropy and also participates in organ readout.

\subsection{Embedding variable-size blocks}

All tiers use one embedding layer despite their different block sizes.
A mean-intensity pyramid is computed by pooling the raw volume at the four supported resolutions.
For token $i$, the entry at its tier and block location gives its mean-intensity input $\boldsymbol{\mu}_i$ in constant time after pyramid construction.
The learned feature input is sampled at the token's normalized center:
\[
  \mathbf{f}_i=\mathcal{U}(\mathbf{F},\tilde{\mathbf{c}}_i),
\]
where $\mathcal{U}$ is trilinear interpolation.
Concatenating these inputs gives the content and tier embedding
\[
  \mathbf{z}_i^{\mathrm{content}}
  =\mathbf{W}_v[\mathbf{f}_i\parallel\boldsymbol{\mu}_i]
   +\mathbf{b}_v+\mathbf{e}_{\lambda_i}.
\]
Sampling the shared field preserves a differentiable path from the VLM objective to the convolutional stem.

\paragraph{Continuous positional encoding.}
A learned volumetric field $\Phi:[0,1]^3\rightarrow\mathbb{R}^d$ is sampled trilinearly at $\tilde{\mathbf{c}}_i$ and added to the content embedding, as specified by
\begin{equation}
  \mathbf{z}_i=\mathbf{z}_i^{\mathrm{content}}+\Phi(\tilde{\mathbf{c}}_i).
  \label{supp:eq:token-embedding}
\end{equation}
The encoding depends on physical location rather than sequence rank, so anatomical sorting does not change a token's spatial encoding.
Tier embeddings separately identify block size.

\subsection{Bidirectional Mamba trunk}

Each of the $T$ residual blocks has independent forward and backward Mamba-2 mixers.
For the sequence tensor $\mathbf{X}^{(\ell)}$, the update is
\begin{equation}
\begin{aligned}
  \mathbf{X}^{(\ell+1)}=\mathbf{X}^{(\ell)}+\tfrac{1}{2}\big[&
    \vec{\Delta}(\operatorname{LN}(\mathbf{X}^{(\ell)}))\\
    +{}&\overleftarrow{\Delta}(\operatorname{LN}(\mathbf{X}^{(\ell)}))\big].
\end{aligned}
\end{equation}
The backward output is aligned to the original sequence positions before averaging.
Anatomy-first ordering makes each organ contiguous in both directions; it does not restrict information flow to within organs.

\subsection{Spatial prior, token affinity, and readout}

For a retained block $\Omega_i$, its organ-specific prior is the mean of the detached lattice probabilities over its finest cells:
\begin{equation}
\begin{aligned}
  m_{k,i}=\frac{1}{|\mathcal{C}_i|}
    \sum_{c\in\mathcal{C}_i}P_{4,k}(c),\\
  \mathcal{C}_i=\{c\in\mathcal{B}_\Lambda:c\subseteq\Omega_i\}.
\end{aligned}
\end{equation}
A two-layer pointwise affinity MLP predicts one sigmoid score per organ from each contextualized token:
\[
  a_{k,i}=\sigma(\operatorname{MLP}(\mathbf{t}_i)_k),
  \qquad W_{k,i}=m_{k,i}a_{k,i}.
\]
These scores provide appearance-dependent support inside the spatial prior.
The multiplicative gate reduces a token's contribution when either source gives low support; it cannot guarantee recovery of anatomy omitted by the prior or by background truncation.
A learned query $\mathbf{q}_k$ uses these weights in cross-attention. An organ-specific projection $\mathbf{g}_k$ and L2 normalization give
\begin{equation}
\begin{aligned}
  \mathbf{e}_k=\operatorname{L2}\!\big(\mathbf{g}_k\operatorname{CrossAttn}\big(\mathbf{q}_k,\\
  \{\mathbf{t}_i\}_{i=1}^{n};\{W_{k,i}\}_{i=1}^{n}\big)\big).
\end{aligned}
\label{supp:eq:organ-readout}
\end{equation}
The readout uses all organ channels for each block, even though sorting assigns only one hard organ label to that block.
Reference token labels supervise the affinity head with binary cross-entropy.
Figure~\ref{supp:mech-readout} visualizes the prior, affinity, and resulting attention separately.

\subsection{Organ-level vision--language supervision}
\label{supp:alignment}

Structured reports provide one description per organ.
A frozen BiomedBERT encoder, followed by a trainable linear projection and L2 normalization, produces the text embeddings.
For studies $j,l$ and organ $k$, define the binary pair label
\begin{equation}
  y_k^{jl}=\mathbb{I}\!\left[j=l\ \text{or}\
    (\operatorname{normal}_k(j)\land\operatorname{normal}_k(l))\right].
\end{equation}
The binary cross-entropy is evaluated on logits:
\[
  \ell_{\mathrm{BCE}}(S,y)
  =-y\log\sigma(S)-(1-y)\log\sigma(-S).
\]
For a batch of $b$ studies, the text objective is
\begin{equation}
\begin{aligned}
  S_k^{jl}&=\exp(\tau)\langle\mathbf{e}_k^j,\mathbf{u}_k^l\rangle,\\
  \mathcal{L}_{\mathrm{text}}
    &=\sum_k\frac{1}{b^2}\sum_{j,l=1}^{b}
      \ell_{\mathrm{BCE}}(S_k^{jl},y_k^{jl}).
\end{aligned}
\label{supp:eq:text-objective}
\end{equation}
Here, $\tau$ is a learned log-scale. The $0/1$ labels above correspond to signed labels $2y_k^{jl}-1$ in the generic sigmoid formulation in Section~\ref{appendix:preliminaries}.
Thus, off-diagonal pairs of normal organs are positive in addition to matched image--report pairs.
Organs truncated by the field of view are left out of alignment.
The text objective, anatomy Dice loss, and token-affinity binary cross-entropy jointly train their respective paths.
Figure~\ref{supp:mech-alignment} illustrates the organ-wise pairing.

\subsection{Optimization and supervision paths}
We train for 40 epochs using AdamW, an effective batch size of 40, a learning rate of $10^{-4}$, and weight decay of $5\times10^{-2}$ on four NVIDIA H100 GPUs with 94\,GB memory each. Table~\ref{supp:tab:configuration} summarizes the model and optimization settings.
The objectives have different roles: Dice supervises anatomy prediction, token-label binary cross-entropy supervises organ affinity, and the image--text objective learns the shared representation space. Because the stem is shared, it receives representation-learning gradients through sampled token features as well as anatomy-supervision gradients. Detaching the predicted spatial lattice prevents downstream readout and routing from optimizing the anatomy head indirectly.

\section{Evaluation protocol}
\label{supp:evaluation}

\subsection{Zero-shot classification}
All encoders are frozen for zero-shot evaluation on the Merlin test partition. The common evaluation panel comprises 19 organs and 30 findings, retaining units with at least 20 positives. Study-level embeddings are evaluated for all models, with organ-pooled views additionally used for organ-grounded encoders. Models share prompts, evaluation units, reference masks where required by the protocol, and data partitions.
For organ abnormality, the score is obtained from a logit-scaled softmax between one negative-prompt similarity and the maximum similarity over the organ-specific positive-prompt ensemble. Disease scores use the mean cosine similarity to presence prompts minus the mean cosine similarity to absence prompts. We report AUROC for each eligible unit and macro-average over units, so the reported mean does not pool all organ predictions into a single binary task.

\subsection{Supervised classification}
The supervised evaluation uses frozen image encoders. Extracted embeddings are standardized and classified with a class-balanced logistic-regression probe using five-fold stratified cross-validation, following the main-paper protocol. This evaluation measures separability of the learned representations rather than end-to-end adaptation of the visual encoder. The classification endpoint remains the held-out Merlin partition described in Section~\ref{appendix:data}.

\subsection{Anatomical transfer through segmentation}
For AMOS-CT and GEPAR3D, we attach a single-layer segmentation head and jointly fine-tune the head and pretrained visual encoder. We report macro Dice across 16 AMOS organs and 33 GEPAR3D structures. Encoder parameters are updated on the downstream segmentation data, so these experiments assess anatomical transfer after fine-tuning, separately from frozen classification probing and the quality of the routing masks.

\subsection{Computational measurements}
Parameter counts exclude the text encoder. GFLOPs are measured per study using a PyTorch FLOP counter. Custom state-space kernels are not intercepted by that counter, so the AG-VLM GFLOP value is a lower bound, rather than an exhaustive operation count. Peak GPU memory and throughput are measured for image encoding of preprocessed inputs at batch size eight on an H100 with bf16 and TF32 enabled. These encode-only measurements exclude data loading and preprocessing.

% Continue after the six main-paper figures when compiling the appendix on its own.
% If the main paper is included, use its existing figure counter.
\ifnum\value{figure}=0\relax
  \setcounter{figure}{6}
\fi
\begingroup
\raggedbottom
\setlength{\intextsep}{8pt plus 2pt minus 2pt}
\setlength{\dbltextfloatsep}{10pt plus 2pt minus 2pt}
\captionsetup{labelfont=bf,skip=6pt,justification=justified,singlelinecheck=false}

% This chart follows F.4 in a single column. Subsequent figures span both columns.
\begin{figure}[!htbp]
  \centering
  \includegraphics[width=\columnwidth]{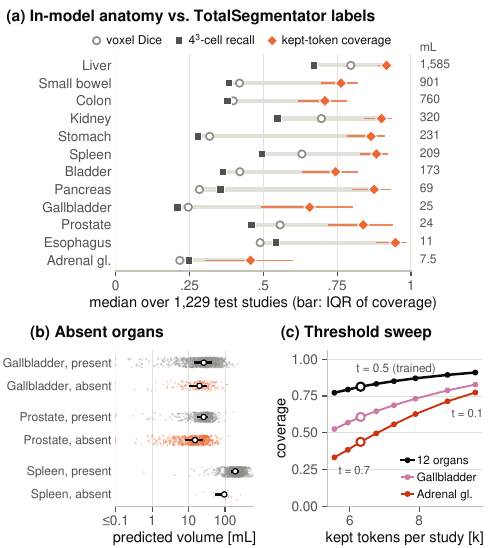}
  \caption{\textbf{Anatomical agreement and routing coverage.}
      Analysis of 1,229 Merlin test studies and 12 reported structures.
      (a) Voxel Dice, $4^3$-cell recall, and retained-token coverage, ordered by median reference volume; bars show the coverage interquartile range.
      (b) Predicted volumes when an organ is present or absent from reference labels.
      (c) Coverage versus retained-token count as the routing threshold varies; the highlighted operating point is $0.5$.}
  \label{supp:anatomy-errors}
  \label{fig:anatomy}
\end{figure}

\section{Anatomy coverage and\texorpdfstring{\hfill\break}{ }architectural overview}
\label{supp:errors}

% Queue this diagram here so it can appear over the two columns of discussion.
\begin{figure*}[!t]
  \centering
  \includegraphics[trim={0 8bp 0 8bp},clip,width=\textwidth]{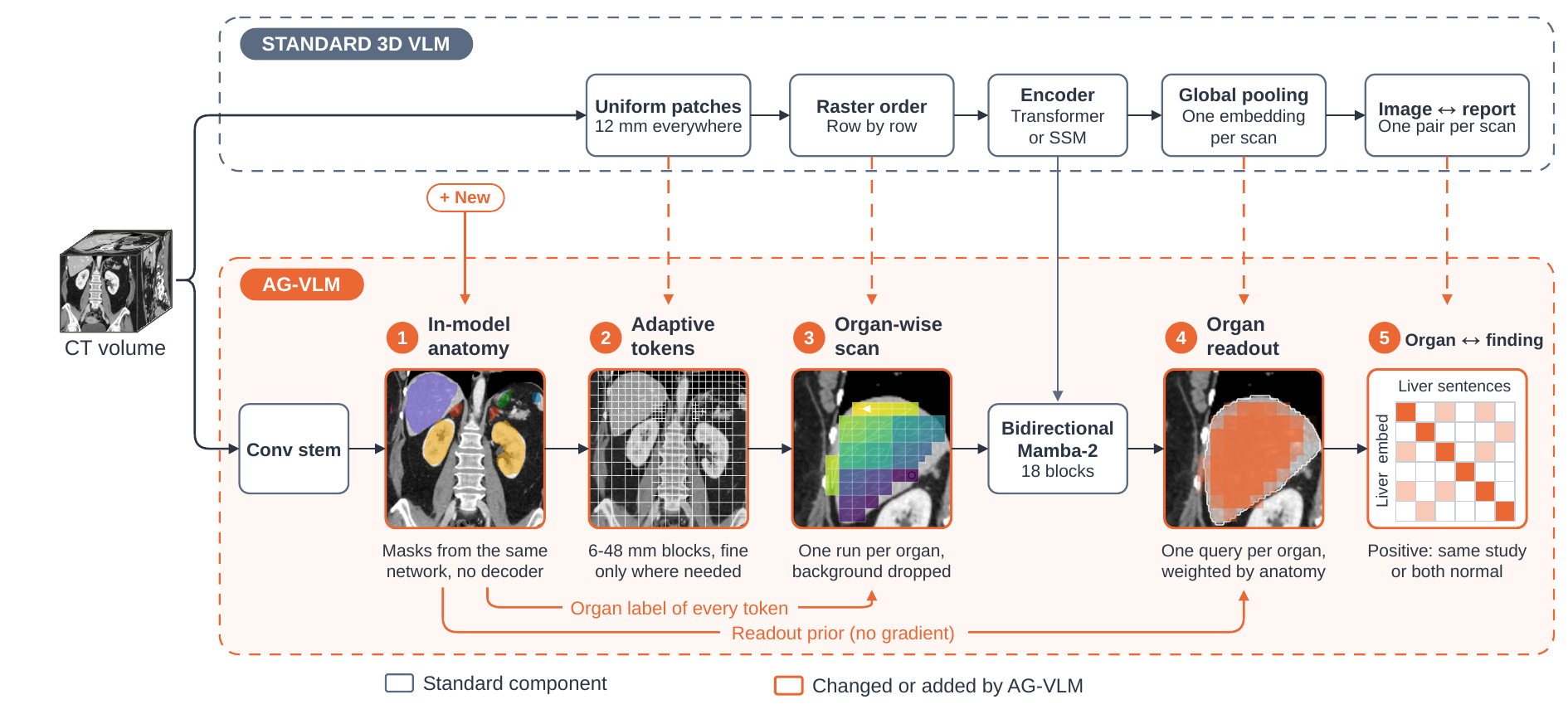}
  \caption{\textbf{Architectural changes introduced by AG-VLM.}
      The schematic comparison identifies five mechanisms: in-model anatomy prediction, adaptive patching, anatomy-first serialization, organ-specific readout, and organ--sentence alignment.
      The stem is shared by anatomy prediction and token embedding. Predicted anatomy determines hard layouts and labels and supplies the detached soft readout prior; these quantities differ from query attention. A bidirectional Mamba-2 trunk contextualizes the tokens.
      The mechanisms are detailed in Figures~\ref{supp:mech-anatomy}--\ref{supp:mech-alignment}.}
  \label{supp:arch-changes}
  \label{fig:arch-changes}
\end{figure*}

\subsection{Segmentation agreement and coverage}
Figure~\ref{supp:anatomy-errors}a compares voxel Dice, $4^3$-cell recall, and retained-token coverage. Dice measures mask agreement; cell recall measures selection of reference-positive anatomy on the routing lattice.

\noindent If $\mathcal{K}$ is the union of blocks passed to the trunk, coverage~is
\begin{equation}
\operatorname{Coverage}_k=\frac{|M_k\cap\mathcal{K}|}{|M_k|},\qquad |M_k|>0.
\end{equation}
Coverage can exceed Dice because retained blocks extend beyond thresholded mask support. Fine blocks nevertheless do not guarantee coverage when erroneous labels cause anatomical regions to be discarded. Median coverage is at least $0.7$ for 10 of the 12 reported structures, but is lower for the gallbladder ($0.66$) and adrenal glands ($0.46$). The references are anatomical labels rather than expert tumor delineations.

\subsection{Responses when a reference organ is absent}
Figure~\ref{supp:anatomy-errors}b compares predicted volumes when reference labels contain or omit the gallbladder, prostate, or spleen. Nonzero predictions in the omitted group expose false support relative to the reference. Label absence alone does not establish its clinical cause. Because the prediction guides token retention and readout, focused attention does not by itself establish organ presence.

\subsection{Coverage--token trade-off}
Lowering the threshold on $\mathbf{P}_4$ retains more blocks and increases coverage, including for the gallbladder and adrenal glands (Figure~\ref{supp:anatomy-errors}c). The configured threshold is $0.5$. The sweep changes routing with the trained model; it does not measure a corresponding classification improvement.

\subsection{Scope of the evidence}
The partition guarantee applies before background truncation. Neither readout nor affinity can recover features from discarded tokens. Sorting guarantees contiguity of assigned labels, rather than their correctness or spatial adjacency between organs. These anatomical analyses concern a Merlin subset and the reported structures. Their coverage, attention maps, and classification results address different questions and do not alone establish robustness across body regions, scanners, postoperative states, or rare findings.

\subsection{Architectural overview}
Figure~\ref{supp:arch-changes} shows how the components illustrated in Section~\ref{supp:mechanisms} fit together in AG-VLM.

\section{Organ-specific readout and\texorpdfstring{\hfill\break}{ }cross-study tokenization}
\label{supp:qualitative}
\subsection{Readout across anatomical structures}
Figure~\ref{supp:organ-readout} shows where each of the twelve organ queries assigns weight relative to the reference contours.

\subsection{Variation across studies}
The five studies in Figure~\ref{supp:diverse} illustrate how anatomy and scan extent change adaptive blocks and sequence lengths under one resolution policy, retaining approximately 4.5k--8.9k tokens.

\begin{figure*}[p]
  \centering
  \includegraphics[width=\textwidth]{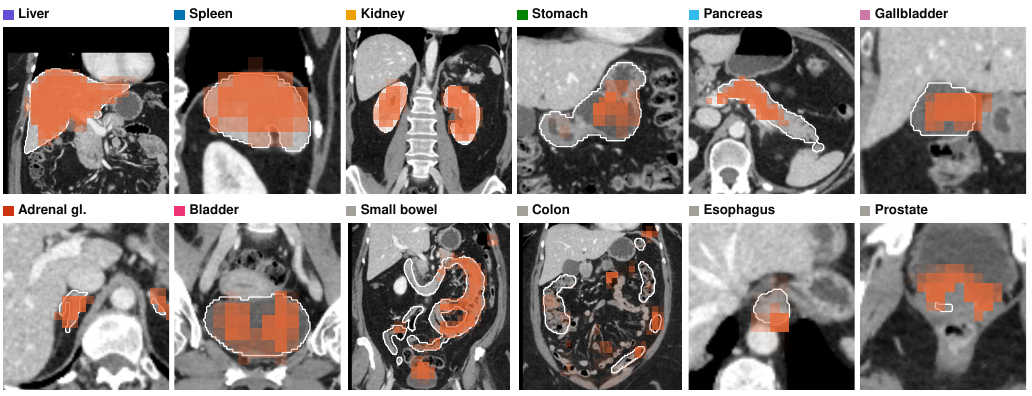}
  \caption{\textbf{Organ-query readout across twelve structures.}
      Orange maps show query weights and white contours show reference anatomy.
      Liver, spleen, kidney, and bladder queries concentrate much of their support within the reference anatomy. Pancreas, adrenal-gland, and esophageal panels include narrow or small regions; stomach, bowel, colon, and prostate panels also show omissions or extra-organ responses.
      These weights describe feature aggregation rather than segmentation boundaries or calibrated lesion probabilities, motivating separate evaluation of coverage and false anatomical support.}
  \label{supp:organ-readout}
  \label{fig:organ-readout}
\end{figure*}

\begin{figure*}[p]
  \centering
  \includegraphics[width=\textwidth]{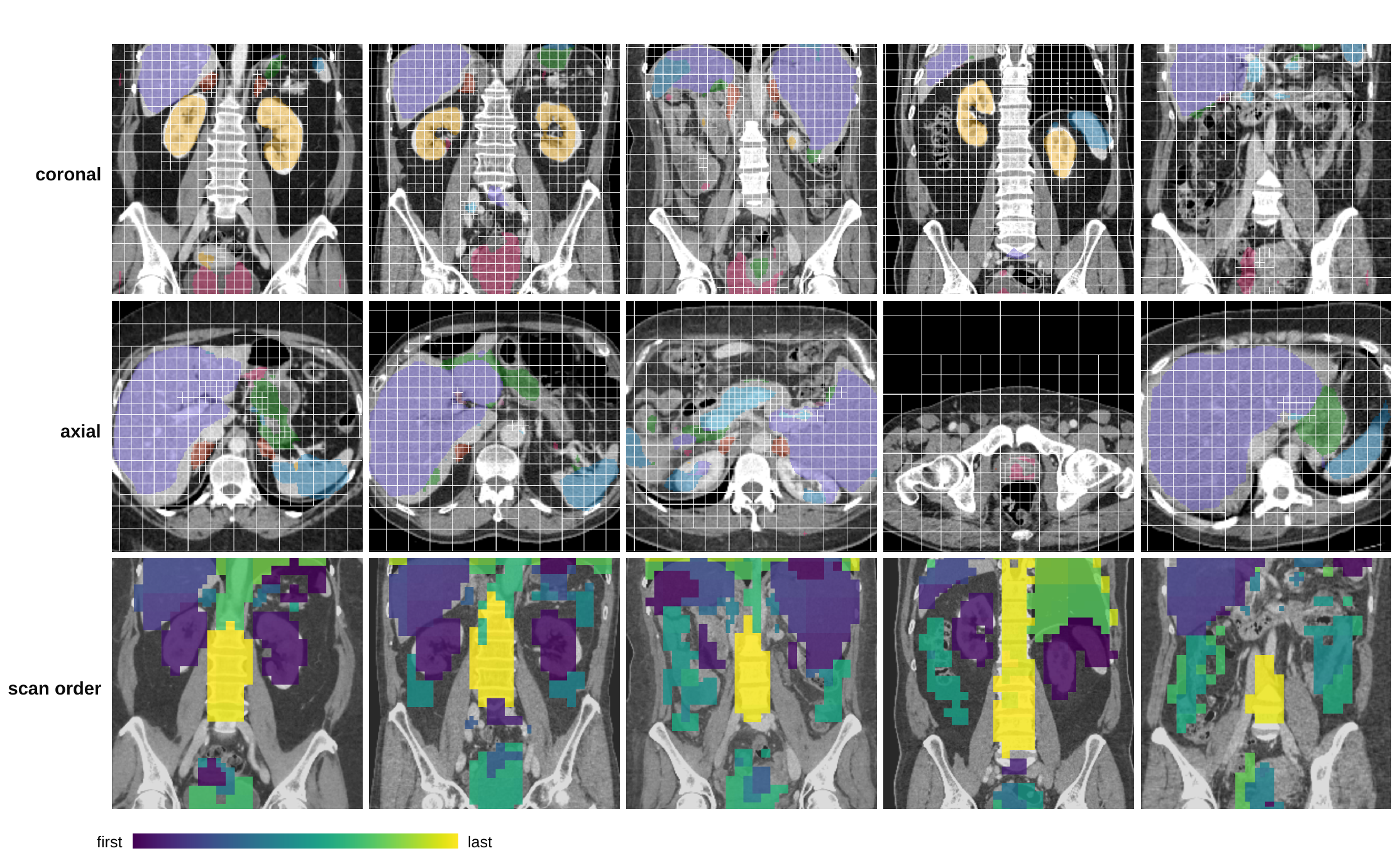}
  \caption{\textbf{Tokenization across studies.}
      Each column shows one study. Coronal and axial views show anatomy and block boundaries. The bottom row shows sequence position after removing the gray background tokens.}
  \label{supp:diverse}
  \label{fig:diverse}
\end{figure*}

% Keep figure-only headings with their artwork. The trim values remove only
% blank vertical margins in the supplied PDFs, leaving the full width intact.

\begin{figure*}[p]
  \section{Mechanism illustrations}
  \label{supp:mechanisms}
  \subsection{In-model anatomy prediction}
  \centering
  \includegraphics[trim={0 45bp 0 4bp},clip,width=\textwidth]{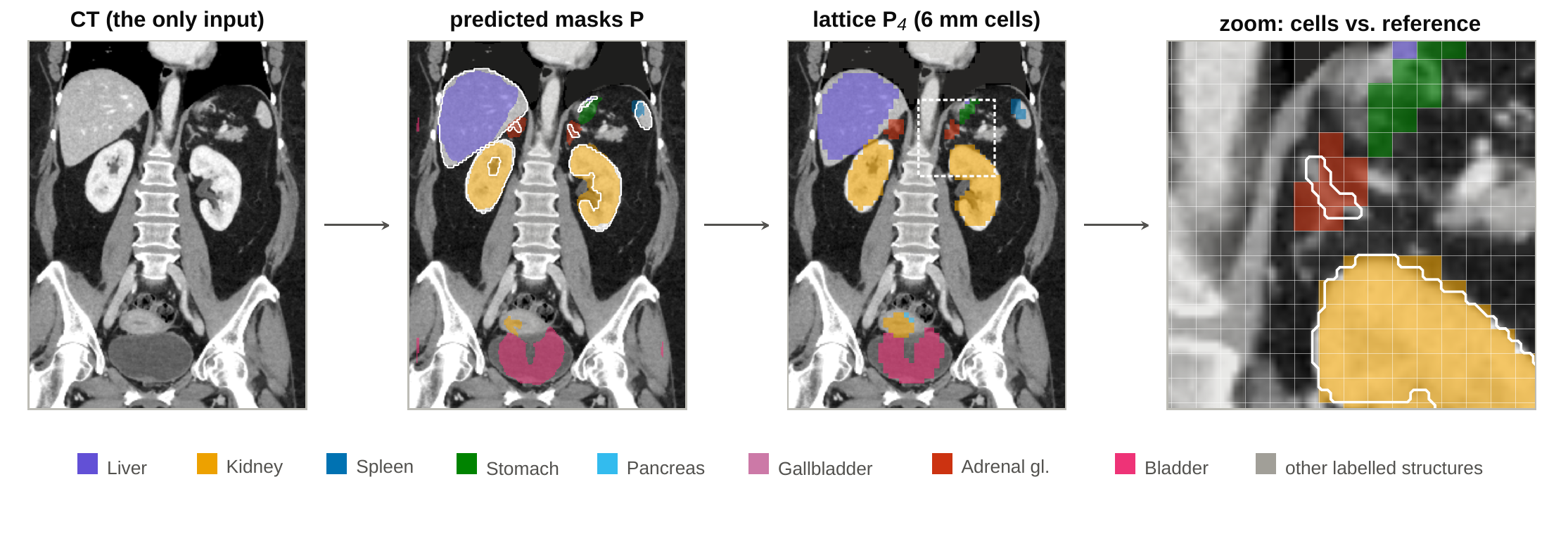}
  \caption{\textbf{Predicting the anatomical lattice.}
      A shared stride-8 stem and pointwise head produce organ logits. Interpolation and $4^3$-cell averaging yield detached probabilities $\mathbf{P}_4$. Hard labels guide routing; soft probabilities support readout. The zoom exposes boundary errors (Appendix~\ref{appendix:arch}).}
  \label{supp:mech-anatomy}
  \label{fig:mech-anatomy}
\end{figure*}

\begin{figure*}[p]
  \subsection{Adaptive token construction}
  \centering
  \includegraphics[trim={0 8bp 0 12bp},clip,width=\textwidth]{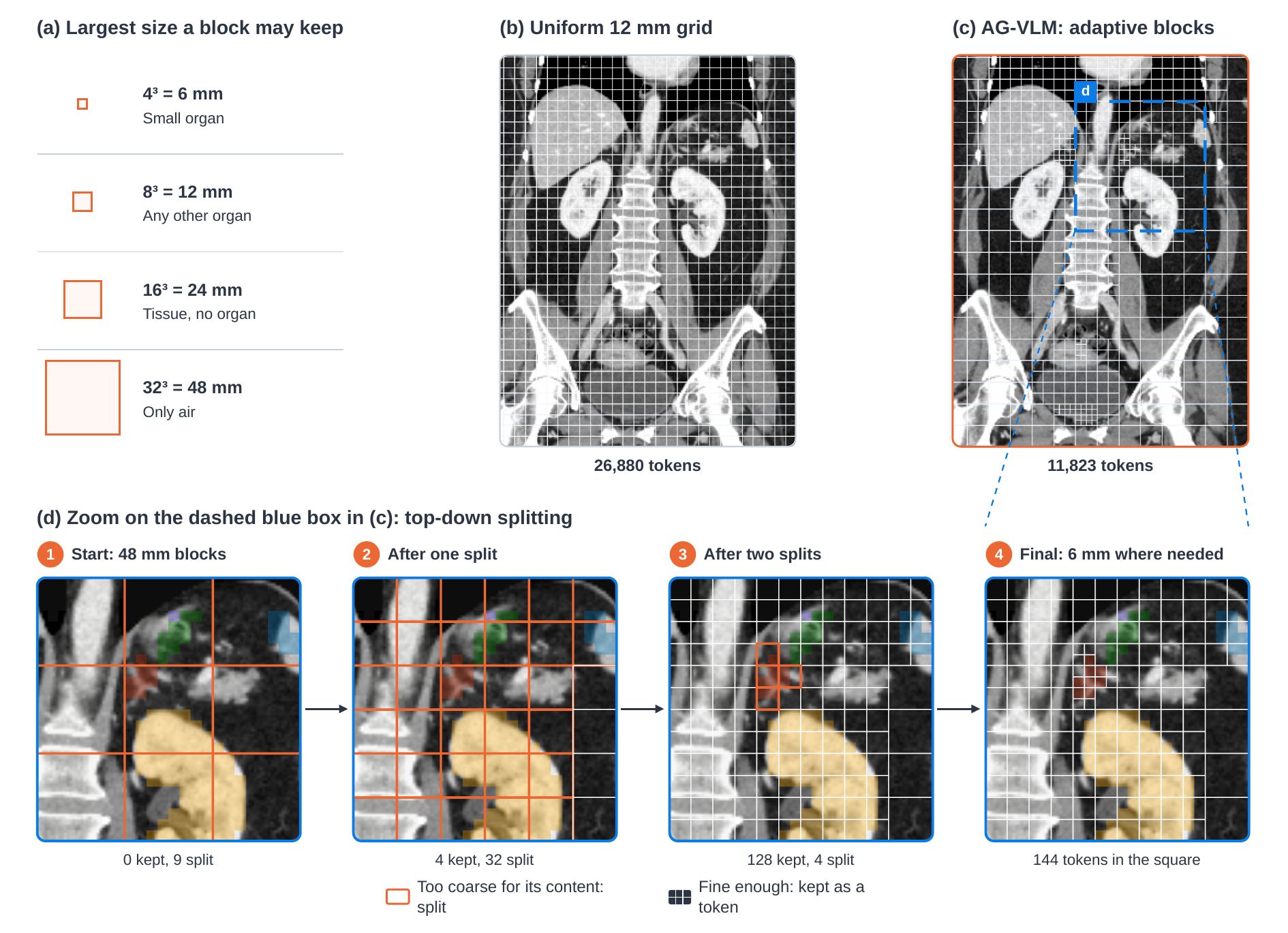}
  \caption{\textbf{Adaptive block construction.}
      Target resolution guides eight-way subdivision. Blue blocks are retained and orange blocks are split; the resulting leaves tile the padded volume before background removal (Appendix~\ref{appendix:partition}).}
  \label{supp:mech-tokens}
  \label{fig:mech-tokens}
\end{figure*}

\begin{figure*}[p]
  \subsection{Anatomical scan and background truncation}
  \centering
  \includegraphics[width=\textwidth]{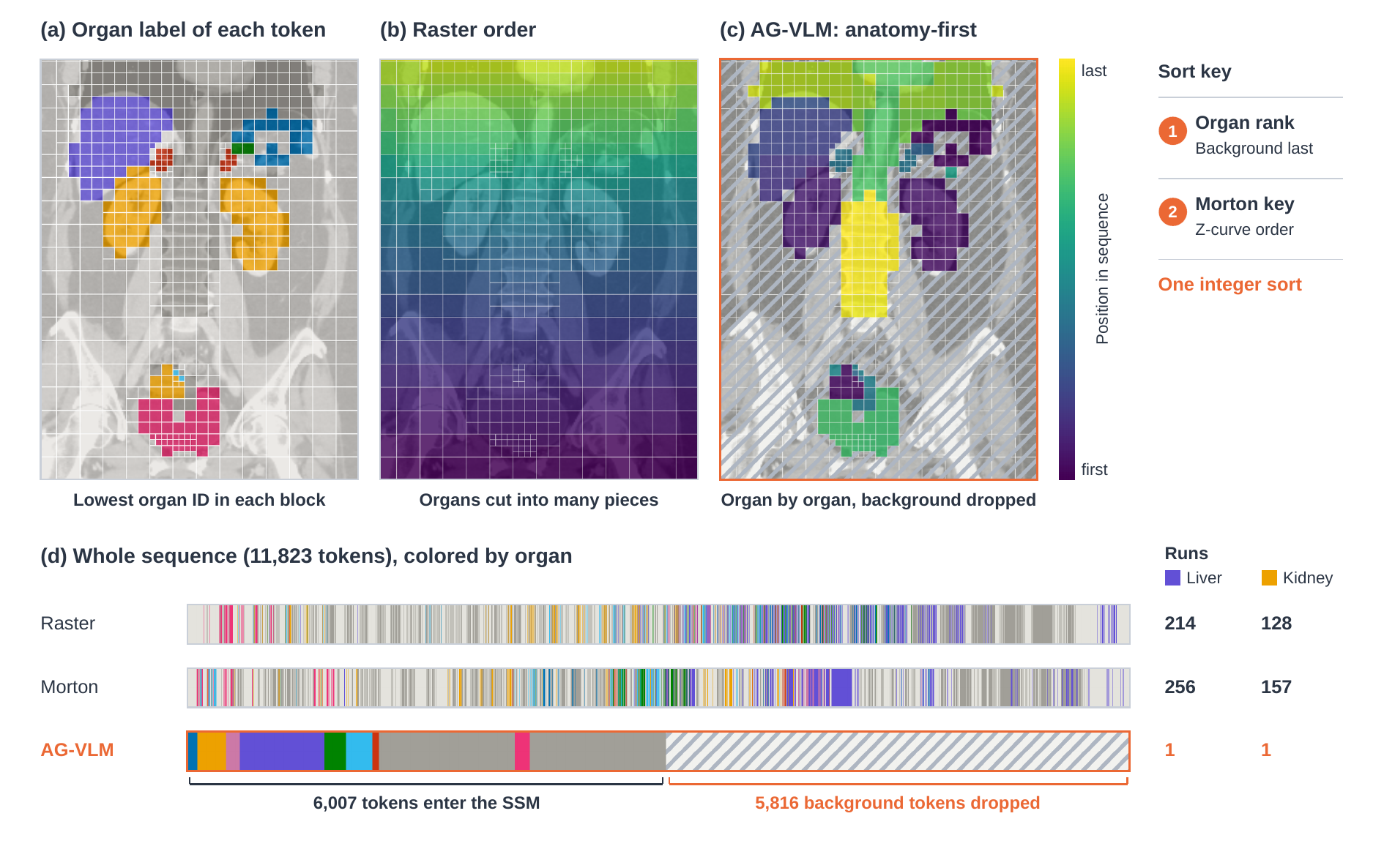}
  \caption{\textbf{Anatomy-first serialization.}
      Sorting by organ rank and Morton key collects each organ into one run. Removing the 5,816-token background suffix leaves 6,007 tokens in this study (Appendix~\ref{appendix:sorting}).}
  \label{supp:mech-scan}
  \label{fig:mech-scan}
\end{figure*}

\begin{figure*}[p]
  \subsection{Anatomy-guided organ readout}
  \centering
  \includegraphics[trim={0 18bp 0 40bp},clip,width=\textwidth]{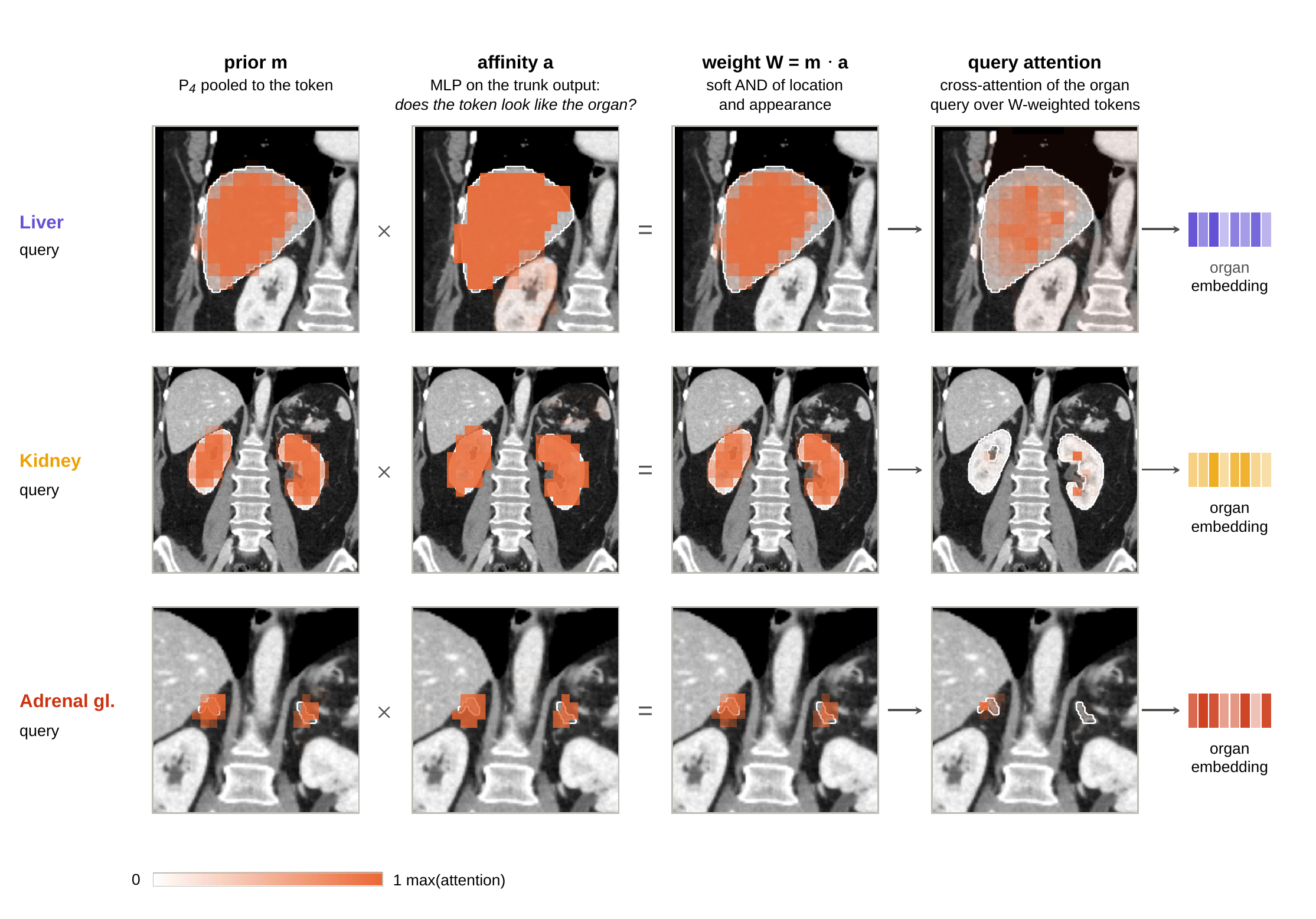}
  \caption{\textbf{Anatomy-guided readout.}
      The anatomical prior and learned affinity combine multiplicatively before query attention. White contours show reference organs. Attention is normalized within each panel and cannot recover discarded features (Appendix~\ref{appendix:arch}).}
  \label{supp:mech-readout}
  \label{fig:mech-readout}
\end{figure*}

\begin{figure*}[p]
  \subsection{Organ-specific image--text alignment}
  \centering
  \includegraphics[trim={0 10bp 0 3bp},clip,width=\textwidth]{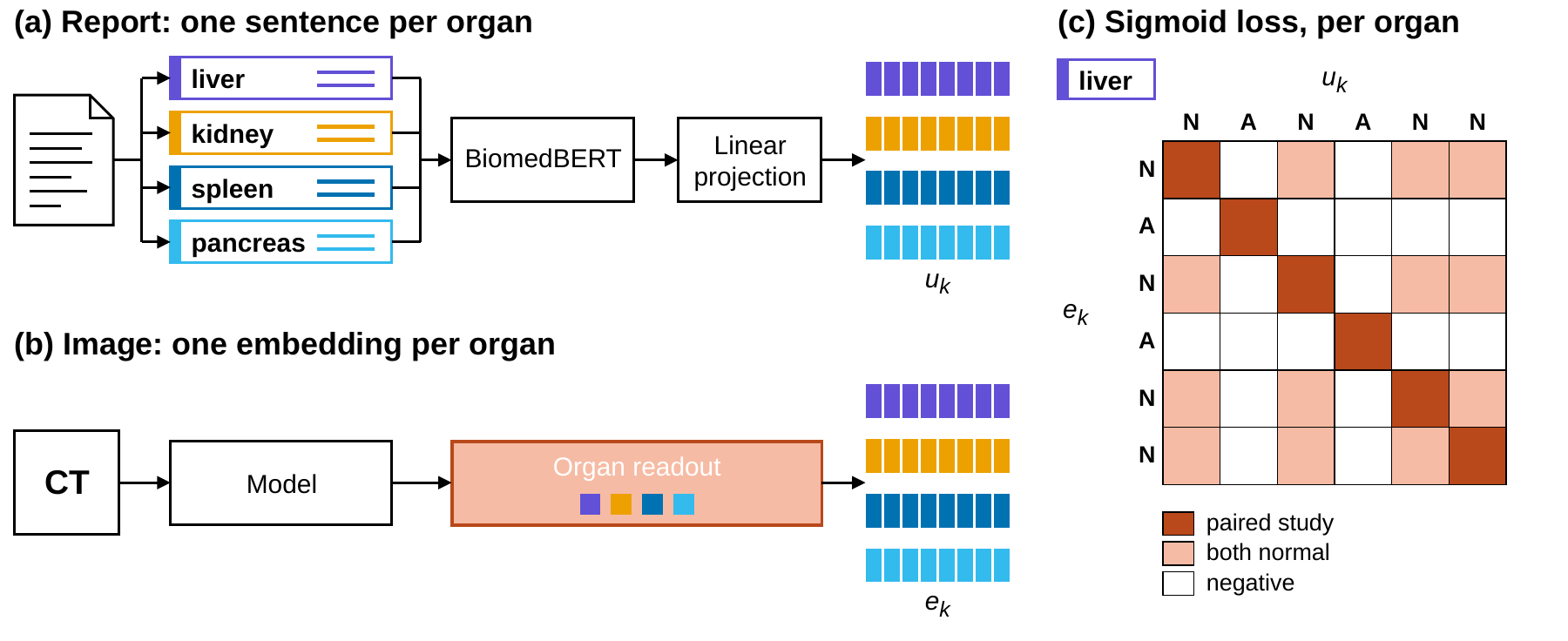}
  \caption{\textbf{Organ-specific alignment.}
      BiomedBERT encodes report sentences; organ queries supply image embeddings. Matched studies and pairs of normal organs form positive pairs. The normal/abnormal pattern is schematic (Section~\ref{supp:alignment}).}
  \label{supp:mech-alignment}
  \label{fig:mech-alignment}
\end{figure*}

% Place all remaining double-column figures before the bibliography.
\clearpage
\endgroup


%\input{appendix}

\end{document}